%% file: arxiv.tex
\documentclass[11pt,oneside,a4paper]{article}
\usepackage[top=1 in, bottom=1 in, left=0.85 in, right=0.85 in]{geometry}
\usepackage[hidelinks]{hyperref}
\usepackage{multirow}
\usepackage{booktabs}
\usepackage[table,xcdraw]{xcolor}
\usepackage{amsmath,amssymb,graphicx,url}
\usepackage{thmtools,thm-restate,wrapfig,enumitem,mathabx}
\usepackage{float}
\usepackage{graphicx}
\usepackage{subcaption}
\usepackage{microtype}

\usepackage{algorithm}
\usepackage{algorithmic}

\usepackage{placeins}

\title{Janus: Demand-Aware Resource Provisioning
with Fine-Grained Admission Control in Microservices}
\author{Xinrui Liu \\ShanghaiTech University \\ liuxr2023@shanghaitech.edu.cn
\and Hongchen Cao \\ShanghaiTech University  \\ caohch2023@shanghaitech.edu.cn
\and Xin Liu \\ShanghaiTech University \\ liuxin7@shanghaitech.edu.cn
\and Jingzhu He \\ShanghaiTech University \\ hejzh1@shanghaitech.edu.cn
\and Yong Zhou \\ShanghaiTech University \\ zhouyong@shanghaitech.edu.cn
\and Yuanming Shi \\ShanghaiTech University \\ shiym@shanghaitech.edu.cn
\and Honglin Hu \\ShanghaiTech University \\ huhl1@shanghaitech.edu.cn}
\date{}

\begin{document}

\maketitle

\begin{abstract}
Guaranteeing strict Service-Level Agreements (SLAs) under resource-constrained cloud environments remains a fundamental challenge for modern microservice systems. Despite advances in auto-scaling, existing resource orchestration frameworks typically admit all incoming requests and rely solely on reactive scaling, which lags behind rapid congestion buildup and fails to proactively prevent SLA violations. As a result, these approaches do not fundamentally address the system overload that frequently occurs under realistic traffic conditions. 
In this paper, we present {\bf Janus}, an adaptive resource management framework that enables proactive coordination between admission control and resource allocation. Janus integrates two latency-driven mechanisms: adaptive admission control and demand-aware resource allocation. By detecting real-time congestion signals, Janus regulates incoming requests via a pre-ingress buffer without sacrificing throughput and adjusts resource provisioning based on short-term latency dynamics, preventing overload before internal queues build up.
We evaluate Janus using open-source microservice benchmarks on a large-scale distributed cluster. Janus consistently meets SLA targets, reducing average latency by up to 79.97\% while lowering resource usage by up to 58.90\% across diverse workload patterns compared to state-of-the-art baselines.
\end{abstract}

\input{arxiv-body}
\newpage
\bibliographystyle{plain}
\bibliography{arxiv}
\end{document}

%% file: arxiv-body.tex
\section{Introduction}\label{Intro}
Microservice architecture has emerged as the de facto paradigm for deploying large-scale cloud applications, leveraged by leading cloud providers such as
Netflix~\cite{Netflix}, Amazon~\cite{Amazon_Web}, and Google~\cite{Google_Cloud}, to achieve unprecedented modularity and operational flexibility.
Despite the benefits in fault tolerance and flexibility, this architectural shift introduces significant challenges in satisfying the strict SLA
constraints while minimizing resource consumption, mainly due to the complex interdependency of services and their diverse resource requirements \cite{ZhouPengXie_21}. 
These challenges are further complicated 
in the presence of traffic fluctuation and workload variation.

Real-world production data from Alibaba and AWS Lambda shows that SLA violations can occur even when overall cluster utilization remains low~\cite{CheChaAnw_18}, suggesting that performance degradation is not simply caused by capacity exhaustion. Instead, prior work has shown that flooding a system with excessive requests can trigger congestion collapse, severely degrading performance and creating bottlenecks that reduce both resource efficiency and service quality~\cite{Jac88, HPCC_19, MisSahPar_20, AgaAgaMon_22}. However, existing microservice resource management frameworks follow an \textit{admit-first, react-later} paradigm: all incoming requests are admitted by default, and overload is mitigated solely through reactive scaling. Due to the inherent delay of scaling operations, transient demand surges quickly lead to queue buildup, inefficient resource utilization, and latency amplification, causing severe SLA violations before the system can stabilize.

These observations highlight a fundamental gap: preventing overload requires not only adjusting resource capacity but also regulating the rate at which requests enter the system. This calls for a coordinated framework that jointly performs admission control and resource allocation, enabling the system to proactively manage congestion and maintain stable performance under dynamic workloads.
To further validate these observations, we conduct extensive profiling using the SocialNetwork benchmark from DeathStarBench~\cite{GanZhaChe_19}. Our study uncovers three key insights into the roles of admission control and resource allocation, which jointly guide the design of Janus.

\textbf{Insight 1: 
Heterogeneous latency dynamics require fine-grained, adaptive resource allocation mechanisms.
} 
Microservice serving systems arise from complex interactions across service dependency graphs. Under the same workload intensity, different request types exhibit distinct latency characteristics, and even the same request type can experience significantly different performance across workload patterns, revealing strong heterogeneity in system behavior. Prior approaches that rely on coarse-grained signals, such as dependency-level models or request-per-second (RPS) prediction~\cite{NisPetCar_20, YuanWangFu_25, sinan-asplos2021, HeTuWag_23}, fail to capture this heterogeneity and therefore lack the precision needed for stable resource scheduling. The suboptimal configurations can further trigger cascading congestion that persists long after the initial burst. Moreover, as shown in Fig.~\ref{fig:workload-rps}, real-world workloads exhibit stochastic fluctuations and rapid dynamics, making accurate offline prediction difficult. These observations indicate that resource management must rely on fine-grained, online latency signals and continuously adapt to heterogeneous and evolving workload conditions.

\begin{figure*}[t]
    \centering
    \begin{subfigure}[t]{0.45\textwidth}
        \centering
        \includegraphics[height=4.0cm]{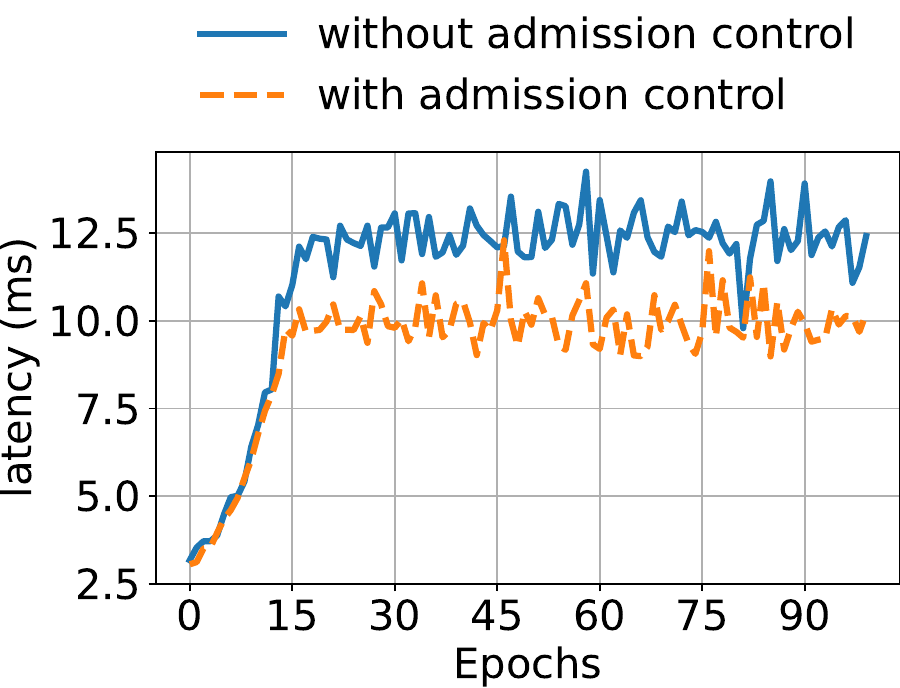}
        \caption{Admission control reduces latency.}
        \label{fig:insight2}
    \end{subfigure}
    \hfill
    \begin{subfigure}[t]{0.45\textwidth}
        \centering
        \includegraphics[height=4.0cm]{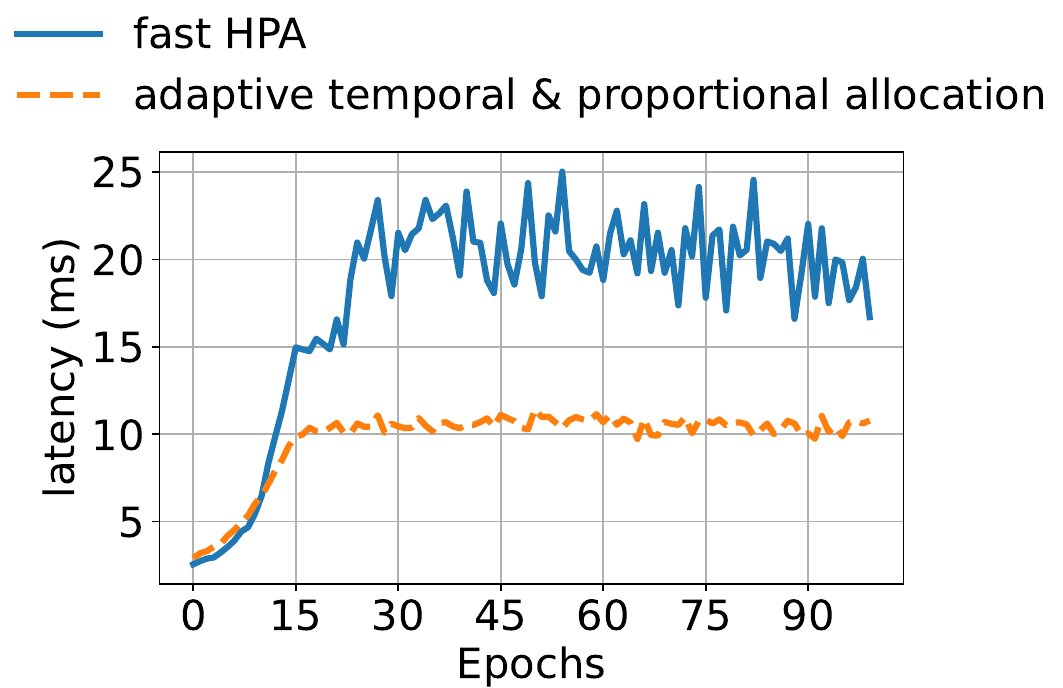}
        \caption{Latency- and demand-aware allocation reduces latency.}
        \label{fig:insight3}
    \end{subfigure}

    \caption{Illustration of Janus's core design principles.}
    \label{fig:insights}
\end{figure*}

\textbf{Insight 2:
Proactive admission control is essential for overload mitigation.
}    
While traditional auto-scaling algorithms improve latency by adjusting resource capacity, the prevailing \textit{admit-first, react-later}  paradigm admits all requests by default and inevitably amplifies system pressure. This practice becomes particularly problematic during traffic surges, where flooding the system with excess requests creates a bottleneck effect that catastrophically deteriorates network performance and service quality. As illustrated in  Fig.~\ref{fig:insight2}, 
implementing fine-grained admission control significantly reduces end-to-end latency compared to the \textit{admit-first} strategy. These findings indicate that performance degradation in microservices is often driven not by raw capacity exhaustion, but by a collapse in resource processing efficiency caused by excessive network congestion. Consequently, proactive admission control is an indispensable prerequisite for safeguarding SLAs in resource-constrained cloud environments.



\textbf{Insight 3: 
Effective resource management requires joint exploitation of 
latency evolution
and demand-aware allocation.
}
While request latency exhibits drastic fluctuations, it evolves gradually 
rather than exhibiting abrupt oscillations 
over short periods. 
This coherence allows a control loop to extract meaningful information from recent latency evolution.
In addition, we argue that effective resource management hinges on demand-aware allocation, where
"demand" is rigorously synthesized from real-time performance metrics such as latency and SLA violation. 
As demonstrated in Fig.~\ref{fig:insight3}, integrating 
latency trend 
with demand-aware allocation powerfully improves system performance compared to the 
fast Horizontal Pod Autoscaler (fast-HPA), 
a more responsive variation of the traditional Kubernetes HPA. 
On the one hand, 
absorbing latency trends allows proactive adjustments,
reducing end-to-end latency before queue build-up. On the other hand, 
demand-aware allocation rigorously
drives the resource demand assessment of services and
ensures more precise resource provisioning.

In this paper, we present {\bf Janus}, a framework motivated by
the classical Network Utility Maximization (NUM) formulation~\cite{kelly_98} that realizes these insights.
Janus proactively coordinates admission control and resource allocation to enforce SLAs.
It operationalizes adaptive resilience by sensing network congestion and workload dynamics to maintain performance stability across fluctuating traffic patterns. The framework uses kernel-level request throttling to admit inflows, preventing system collapse caused by internal queue buildup. 
Unlike load-shedding-based admission control~\cite{ZhouChenLin_18, Rajomon_25, TopFull_24}, which mitigates overload by dropping packets, Janus intercepts excess packets in an admission buffer outside the \texttt{frontend}, thereby alleviating congestion while \textbf{\textit{preserving throughput}}.
Janus unifies a joint orchestration strategy that couples fine-grained admission with a resource allocator to enable precise, demand-aware provisioning.
Our contributions are summarized as follows:
\begin{itemize}
\item We formulate a NUM problem with request priorities to guide Janus’s architecture and control knobs. Its decomposition separates the global SLA/resource objective into two coupled subproblems: admitted-rate control and service-side resource allocation, motivating an admission buffer before the frontend, per-flow admission control, and queue-driven resource management for SLA compliance and latency mitigation.
    \item 
    Janus is the first framework that co-designs admission control with resource scheduling for microservices. It introduces an online feedback-driven architecture to jointly optimize 
request admission and resource configuration in a closed-loop. 
    To avoid interfering with in-network service execution, Janus implements a low-overhead admission control mechanism \textbf{\textit{outside}} the microservice network and deploys it in the Linux kernel for fine-grained rate limiting and microsecond-level traffic shaping.
    \item Janus is deployed on a distributed Kubernetes cluster and evaluated using DeathStarBench 
    across a broad spectrum of workload patterns. 
    The experimental results show that Janus 
    achieves the best performance on latency and resource utilization
    compared to the state-of-the-art baselines in various workload scenarios.
\end{itemize}

\input{arxiv-ProblemFormulation}
\input{arxiv-SystemDesignandImplementation}
\input{arxiv-Experiment}

\input{arxiv-RelatedWork}

%% file: arxiv-ProblemFormulation.tex
\section{Performance Model}


\subsection{Problem Formulation}
\begin{figure}[h]
    \centering
    \includegraphics[width=0.5\linewidth]{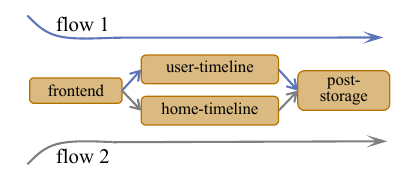}
    \caption{
    We model the microservices as nodes, and abstract the direct inter-service communication as links. A flow is defined as a distinct end-to-end request that follows the inherent execution paths. 
    }
    \label{fig:DAG_example}
\end{figure}

We model a microservice serving system as a directed acyclic graph (DAG) $\mathcal{G}=(\mathcal{N, L})$, where $\mathcal{N}= (n_1, n_2,...,n_k)$ denotes the set of microservices and $\mathcal{L}$ represents the directed communication links encoding functional dependencies between services. 
Let $\mathcal{F}$ denote the set of microservice request flows traversing the system. A request $f \in \mathcal{F}$ enters the system via the entry-point service \texttt{frontend} and then propagates to the downstream services according to the inherent service dependencies.
Fig.~\ref{fig:DAG_example} depicts an example 
that instantiates our model, with nodes and links representing the microservices and direct communication abstractions, respectively, and end-to-end requests as traversing flows.
Without loss of generality, each request $f$ is associated with a source service $s(f)$ and a destination service $d(f)$, where $s(f)\neq d(f)$. 


{\bf Microservice flow balance perspective:} Let $x_f$ denote the admitted rate for flow $f$. 
Let $\mu_{ij}^f$ be the rate at which the packets of flow $f$ are transmitted over link $(i,j) \in \mathcal{L}$. For $\{x_f\}$ to be supported in the network, $\{\mu_{ij}^f\}$ must satisfy the following balance constraint at each node along the route of flow $f$:
\begin{align}
   x_f \mathbb{I}_{s(f)=i,d(f)=d} +\sum_{j:(j,i)\in \mathcal{L}}\mu_{ji}^f\leq\sum_{j:(i,j) \in \mathcal{L}}\mu_{ij}^f, 
   ~\forall{f, i}. 
   \label{constraint1}
\end{align}
where $\mathbb{I}_{s(f)=i,d(f)=d}$ indicates whether service $i$ is the source of flow $f$. The terms $j:(j,i)\in \mathcal{L}$ and $j:(i,j)\in \mathcal{L}$ represent the incoming and outgoing links of the service $i$, respectively. This inequality suggests that the total incoming service rate for flow $f$ must not exceed the total outgoing rate, which is necessary for network stability assurance.

Given that request flows are transmitted over links, 
we denote the link capacity constraint as:
\begin{align}
    \sum_{f \in \mathcal{F}} \mu_{ij}^f \leq c_{ij}, \forall (i,j) \in \mathcal{L},   
   \label{constraint2}
\end{align}
where $c_{ij}$ is the link capacity allocated to $(i,j)$ and $c_{ij} \leq c_{\max}$. This constraint ensures that the system has enough capacity to handle requests.

\label{sec: Throughput Utility Function Maximization}
Our goal is to find appropriate $\{x_f\}$ and $\{\mu^f_{ij}\}$ that optimize the following network utility maximization (NUM) problem:
\begin{align}
     \max_{\{x_f, \mu_{ij}^f\}}  & \quad \sum_{f\in \mathcal{F}}   U_f(x_f) \label{NUM_objective}\\
    \text{s.t.} & \quad  \eqref{constraint1}\hspace{0.2em}\text{and} \hspace{0.2em}\eqref{constraint2}\label{NUM_consts}. 
\end{align}





To solve the NUM problem in \eqref{NUM_objective}--\eqref{NUM_consts}, we introduce its Lagrangian dual to transform the centralized global optimization into distributed optimization subproblems. 
Appending constraint \eqref{constraint1} to the objective with Lagrange multipliers yields
\begin{equation}
\begin{split}
    \max_{\{x_f, \mu_{ij}^f\}} \sum_{f \in \mathcal{F}} U_f(x_f) - \sum_{i,f} \phi_{i}^f \Big( & x_f \mathbb{I}_{s(f)=i, d(f)=d}
     + \sum_{j:(j,i)\in \mathcal{L}}\mu_{ji}^f - \sum_{k:(i,k) \in \mathcal{L}}\mu_{ik}^f \Big).
\end{split}
\label{Lagrange}
\end{equation}

For fixed $\phi_{i}^f$, the maximization over $x$ and $\mu$ can be separated. Then this optimization problem can be decoupled into 
\begin{align}
\textbf{Subproblem 1: }
    \max_{\{x_f\}} \sum_{f \in \mathcal{F}}  \left( U_f(x_f) - \phi_{s(f)}^f x_f \right)
    \label{subproblem1}
\end{align}
and
\begin{align}
\textbf{Subproblem 2: }
    \max_{\{\mu_{ij}^f\}}\sum_{i,f}\phi_{i}^f\Big(\sum_k\mu_{ik}^f-\sum_j\mu_{ji}^f\Big).
    \label{routing}
\end{align}
This decomposition reveals two
complementary control dimensions for microservice
resource management.
Subproblem~1 determines the rate at which
requests are admitted into the microservice
system, while Subproblem~2 characterizes
how the available service capacity should
be scheduled to accommodate admitted traffic.

If the Lagrange multipliers $\phi$ are known, the first subproblem \eqref{subproblem1} is equivalent to
\begin{align}
    \max_{\{x_f\}} U_f(x_f)-\phi_{s(f)}^f x_f, \forall f \in \mathcal{F}.
    \label{congestion_control}
\end{align}
Actually, subproblem 1 \eqref{congestion_control} is the congestion control problem and subproblem 2 \eqref{routing} formulates the routing and scheduling problem~\cite{Srikant_Ying_13}. 
We next solve them sequentially.

\subsection{Admission Control via Throughput Maximization}

In this subsection, we propose the solution for the congestion control problem in \eqref{congestion_control}.

As network congestion propagates backpressure to the \texttt{frontend}, the queue length at \texttt{frontend} serves as a proxy metric for congestion detection and severity assessment.
We define the utility function 
for request $f$ at time $t$ as
\begin{align}
    U_f(x_f(t)) = \delta_f x_f(t) - \frac{\lambda}{2}(x_f(t)-x_f(t-1))^2,
\end{align}
where $\delta_f$ is a hyperparameter that is defined as the queue threshold for the \texttt{frontend} of flow $f$. 
Admission control for flow $f$ will be triggered once the \texttt{frontend} queue length exceeds this value.
In other words, $\delta_f$ defines the safety zone against system congestion. 
The second term acts as a smoothing penalty, discouraging large oscillations in the admitted request rate with a sensitivity parameter $\lambda$. Our utility function aims to maximize network throughput while minimizing drastic changes in the admitted rate that may lead to system instability. 

\begin{figure}[h]
    \centering
    \includegraphics[width=0.45\linewidth]{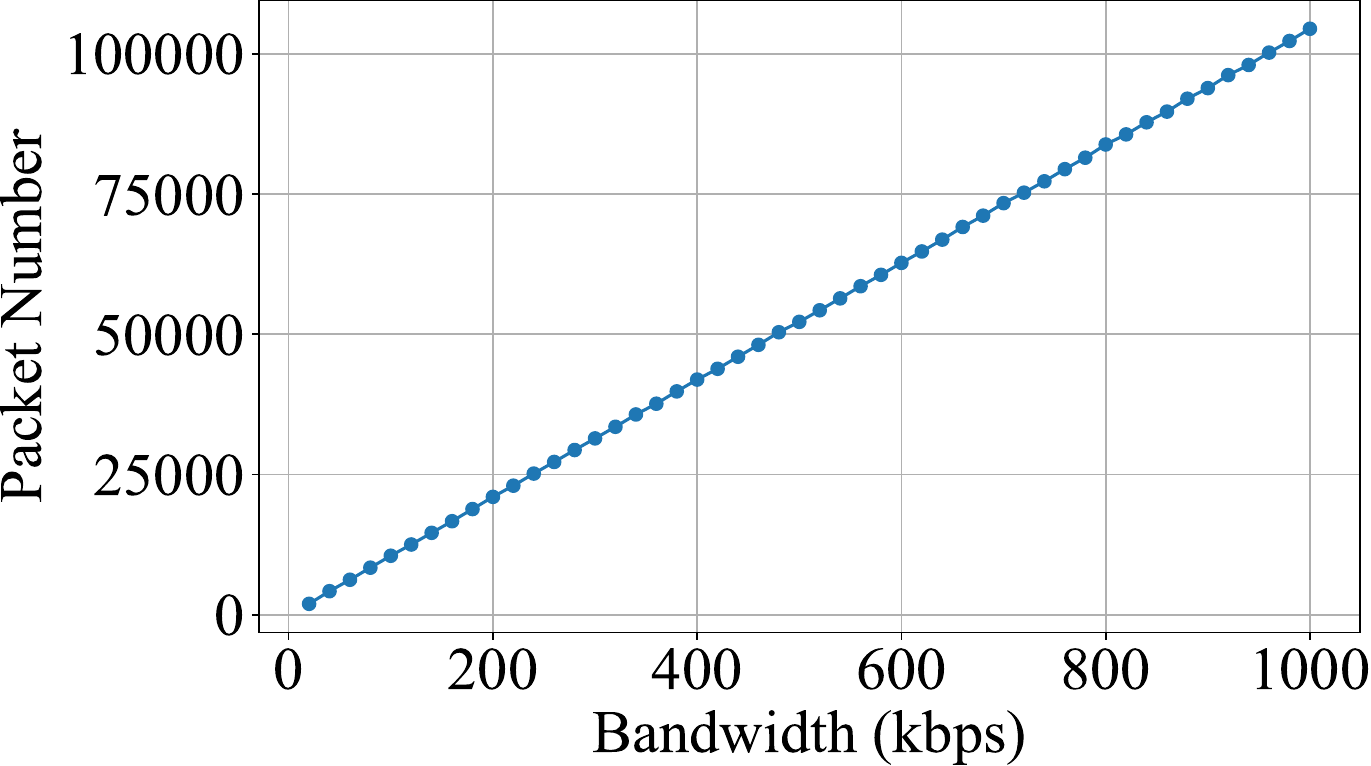}
    \caption{
    Bandwidth-to-Admitted-Packet mapping.
    }
    \label{fig:bw_pktnum}
\end{figure}

The admitted rate $x_f(t)$ at the \texttt{frontend} is primarily regulated by a per-flow rate-limiting mechanism, which dynamically adjusts the underlying bandwidth $b_f(t)$
allocated to each flow $f$. 
To understand the admission logic, we first characterize the mapping from available bandwidth to packet-level admission, where each request is fundamentally manifested as a stream of packets at the network layer.
We conduct a series of experiments and utilize the {\it tcpdump} tool \cite{tcpdump} for packet capturing. 
Interestingly, as shown in Fig.~\ref{fig:bw_pktnum}, the result indicates a clear linear dependence of the packet admission rate on the provisioned bandwidth. We model this linear relationship as 
$x_f(t)=\kappa \cdot b_f(t),$ where $\kappa$ can be accurately learned a priori.
Due to this linear property, maximizing the utility function of the arrival rate
can be turned into maximizing the utility function with respect to bandwidth. 

While direct acquisition of fine-grained queue length across a distributed system is challenging, we leverage the strong correlation between system congestion and request latency: as queues build up, latency invariably rises.
Consequently, we propose to substitute the \texttt{frontend} queue length with the easily measured \texttt{frontend} latency $l_r^f$, formulating as $\phi_i^f=\epsilon \cdot l_r^f$ according to Little's law \cite{Lit_61}, where $\epsilon$ serves as a constant that converts the measured latency into an estimation of the queue length.

To stabilize the control law, we combine the mapping factor $\kappa$ with $\lambda$ into a unified parameter $\lambda'$. 
Then we derive the following closed-form solution for optimal bandwidth allocation:
\begin{align}
    b_f(t) = \left[b_f(t-1) + \frac{\delta_f-\epsilon l_r^f(t)}{\lambda'}\right]_{b_{\min}^f}^{b_{\max}^f}\label{bw solution}.
\end{align}
From an online optimization point of view, Eq.~\eqref{bw solution} implements a stochastic gradient ascent for bandwidth allocation. The numerator $\delta_f-\epsilon l_r^f(t)$ constitutes the stochastic gradient direction, estimated from the instantaneous system measurement $l_r^f(t)$. 
The denominator $\lambda'$ acts as the step size, which normalizes the update magnitude. The sign of the gradient determines the control objective: a positive gradient (i.e., $\delta_f-\epsilon l_r^f(t) \geq 0$) drives the system towards throughput maximization, while a negative gradient (i.e., $\delta_f-\epsilon l_r^f(t) < 0$) guides the admission control for latency reduction.

To further ensure feasible admission decisions, we introduce the clip operator with minimal bandwidth guarantee $b_{\min}^f$ and  maximum bandwidth limit $b_{\max}^f$.
These bounds constrain the bandwidth allocation within a system-stable range. An overly restrictive bandwidth undermines throughput optimization, while an excessively large bandwidth compromises the effectiveness of rate limiting. 


\begin{algorithm}
\caption{Adaptive Admission Control in Janus} 
\begin{algorithmic}[1]
\STATE {\bf Input:} 
bandwidth and latency thresholds $\{b_{a}^f\}$ and $\{\delta_f \}$. \\
\STATE {\bf Initialize:}
admission control flags 
$\{c_f=0 \mid f \in \mathcal{F}\}.$
\FOR{$t=1, \dots, T$}
\FOR{$f \in \mathcal{F}$}
\STATE {\bf Performance Monitoring:} 
\STATE  obtain the frontend latency $l_r^f(t)$.

\IF{$c_f = 0$ and $\delta_f - \epsilon l_r^f(t) \geq 0$}
\STATE {Maintain current bandwidth.}
\ELSE
\STATE {\bf Admission Controlling:} 
\IF{$c_f = 0$}
\STATE $b_f(t) = b_{a}^f$
\STATE $c_f \leftarrow 1$
\ELSE
\STATE  calculate bandwidth 
$b_f(t)$ using 
\eqref{bw solution}.

\ENDIF

\ENDIF



\ENDFOR
\ENDFOR
\end{algorithmic}
\label{algorithm: admission control algorithm}
\end{algorithm}


Initially, Janus sets the bandwidth of each flow to its maximum value.
To implement admission control   
in Algorithm~\ref{algorithm: admission control algorithm}, 
Janus continuously monitors the \texttt{frontend} latency of each flow and triggers 
admission control 
upon detecting the threshold violation. 
Once the admission control is activated, Janus 
sets the bandwidth of the detected flow $f$ to a predefined bandwidth threshold $b_a^f$
and applies the aforementioned control laws for bandwidth update in the subsequent time periods. 
The selection of 
the bandwidth-related
parameters
requires careful but lightweight profiling, 
informed by the relationship between available bandwidth and queueing latency, which we define as the time packets spend waiting in the admission buffer.
We discuss this in Sec.~\ref{experiment}.



\begin{figure}[t]
    \centering
    \includegraphics[width=0.6\linewidth]{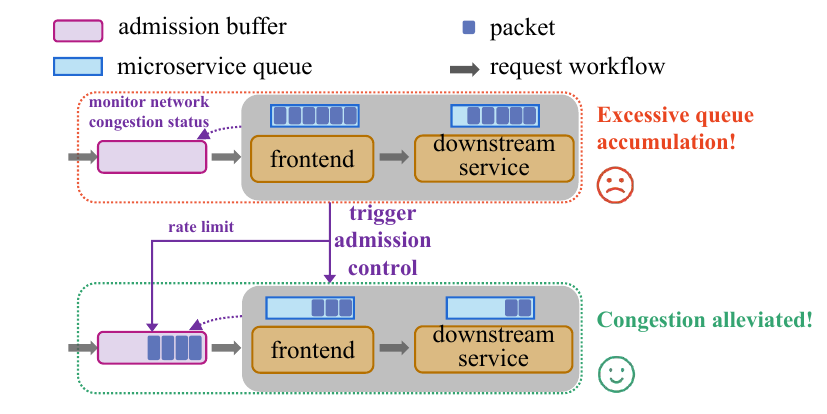}
    \caption{
    Janus mitigates system congestion proactively by rate-limiting packets at the 
    \textit{pre-ingress} admission buffer.
    }
    \label{fig:trigger admission controll}
\end{figure}

To better understand the admission control mechanism, we illustrate Janus's operation using an example depicted in Fig.~\ref{fig:trigger admission controll}. 
Each microservice maintains a buffer for traversing requests. Severe queue backlog can lead to system congestion, resulting in increased response latency. 
Upon detecting such congestion, Janus triggers admission control mechanism, which intercepts the incoming requests externally and temporarily holds them in a dedicated admission buffer. This prevents these requests from entering the congested system, thereby alleviating the system congestion.


\subsection{Resource Scheduling via Adaptive Queue-Balancing}
\label{sec: Queue-Balancing based Resource Optimization}
Subproblem 2 in \eqref{routing} characterizes the service-side
scheduling problem from a backpressure~\cite{TasEph_92} perspective,
where congestion pressure guides the allocation of processing capacity.
However, obtaining the flow-level queue knowledge required for backpressure is difficult in a microservice system. Therefore, we adopt the principle of node-level queue-proportional allocation, where resources are allocated at the service-level based on the aggregate queue length of flows traversing each service, and flow-level resources are determined automatically in proportion to their queue length. 
This approach has been shown to achieve maximum throughput~\cite{LiSri_16} 
and provides a theoretical foundation for using queue length as the resource scheduling signal. Since real queue lengths are difficult to obtain in distributed microservice systems, Janus constructs a latency-driven virtual queue to approximate service pressure and allocates resources proportionally to the estimated queue length.

We first introduce the concept of \textit{featured latency}, which is the core idea of the load balance of Janus. The
\textit{featured latency} enhances the raw latency measurement by accounting for its recent trend. Denoted as $h_n^f(t)$, it evolves as 
\begin{align}
    h_n^f(t+1) = l_n^f(t) + \alpha_n^f(t)\left(l_n^f(t)-l_n^f(t-1)\right),
\end{align}
where $l_n^f(t)$ is the observed latency of flow $f$ at service $n$, $\alpha_n^f(t) \in[-1, 1]$ is a queue-specific coefficient that 
modulates the influence of the historical latency trend on resource scheduling decisions, which is continuously updated to capture changes in queueing behavior and network characteristics. Intuitively, a larger absolute value of $\alpha$ amplifies the influence of the trend, causing the featured latency to adjust more aggressively, whereas a smaller absolute value of $\alpha$ results in a more conservative update, thereby dampening short-term fluctuations.

To automatically learn the optimal $\alpha_n^f$, we employ the Adam optimization algorithm~\cite{DiJiAdam14}, which is well-suited in complex and dynamic scenarios due to its adaptive learning rate mechanism and rapid convergence properties.
In support of this parameter learning,
we define two key sets: 
a featured latency set $\mathcal{H}(t) = \{h_n^f(t)\}_{n \in \mathcal{N}, f \in \mathcal{F}}$, which encapsulates the temporal latency trend across all services and flows, and an actual latency set $\mathcal{A}(t) = \{l_n^f(t)\}_{n \in \mathcal{N}, f \in \mathcal{F}}$, comprising the empirically observed latencies.
To model temporal dynamics and ensure robustness of parameter update, 
these sets are then aggregated into a sliding time window 
$\mathcal{T}=\{t-d+1, t-d+2, \cdots,t\}$ 
of length $d$, forming the training datasets 
$H(t)=\{\mathcal H(t)\}_{t \in \mathcal{T}}$ and $A(t)=\{\mathcal A(t)\}_{t \in \mathcal{T}}$.
To avoid gradient explosion, we normalize
the input data 
to ensure stable convergence. 
For $\tau \in \mathcal{T}$, we let $\mu_{\mathcal H(\tau)}$ and $\sigma_{\mathcal H(\tau)}$ denote the expectation and standard deviation of the featured latencies $\mathcal{H}(t)$, with $\mu_{\mathcal A(\tau)}$ and $\sigma_{\mathcal A(\tau)}$ defined analogously for the actual latencies $\mathcal{A}(t)$. 
Then we derive the normalized featured latency and observed latency:
\begin{align}
\tilde{h}_n^f(\tau) = \frac{h_n^f(\tau)-\mu_{\mathcal H(\tau)}}{\sigma_{\mathcal H(\tau)}} \label{normalized featured latency}\\
\tilde{l}_n^f(\tau) = \frac{l_n^f(\tau)-\mu_{\mathcal A(\tau)}}{\sigma_{\mathcal A(\tau)}}.
\label{normalized observed latency}
\end{align}

The learning objective is to minimize the 
mean squared error (MSE)
between the featured 
and the observed latency across this time window, which is defined as:
\begin{align}
    L_n^f(t) = \frac{1}{|\mathcal{T}|} \sum_{\tau=t-d+1}^t \frac{1}{2}\left(\tilde{l}_n^f(\tau) - \tilde{h}_n^f(\tau)\right)^2.
    \label{adam loss}
\end{align}

Next, we present the load-balancing based resource scheduling algorithm of Janus. While latency is a critical indicator of congestion,
it alone is insufficient for precise resource allocation. 
In stochastic network environments, high latency does not always mean SLA violation.
Conversely, a request with relatively low latency may violate SLA when its SLA is even more stringent.
Therefore, to achieve more accurate resource allocation, the algorithm should be SLA-aware.
To this end, we propose a composite 
queue estimation metric, virtual queue~\cite{queueflower}, which 
combines the service-level average \textit{featured latency} $h_n^f(t+1)$, the flow-level average SLA violation $v_f(t)$ and tail SLA violation $g_f(t)$. 
We define it as:
\begin{align}    
\hat q_{n}(t) = w_1 \sum_{f \in \mathcal F_n}  h_n^f(t+1) + w_2 \sum_{f \in \mathcal F_n} v_f(t) + w_3 \sum_{f \in \mathcal F_n} g_f(t)\label{queue estimation},
\end{align}
where $\mathcal F_n$ denotes the set of flows traversing service $n$. The weight coefficients ($w_1, w_2, w_3$) are tunable parameters that balance the relative importance of the three components. 
The average and tail SLA violations reflect the general and worst-case performance degradation, respectively. 
These two metrics are direct measures of the user-defined guarantee, as they are computed by comparing captured latencies against predefined SLA thresholds.
Consequently, these two metrics serve as more direct and reliable indicators of system health from a global system perspective, 
enabling the scheduler to take corrective actions precisely when SLA violation occurs.

Janus's load-balance-driven resource allocation decisions
aim to distribute resources in proportion to the estimated queue $\{\hat q_n(t)\}_{n \in \mathcal{N}}$.
In microservice systems, pods are the basic units of deployment and scaling, and resource provisioning is performed by
adjusting the number of pods assigned to each
microservice.
Let $x_n$ denote the number of pods
allocated to microservice $n$.
Increasing $x_n$ generally increases the
processing capacity of service $n$, thereby
affecting the feasible service rates.
The detailed resource scaling procedure is summarized in Algorithm~\ref{algorithm resource scheduling algorithm}.
By estimating queue length using the performance feedback and allocating resources proportionally, Janus responds to system performance changes promptly and ensures adaptive resourcing-on-demand.
The Adam optimizer terminates upon reaching a maximum iteration count $m$ or the loss falls below a predefined threshold $\xi$. 
This enables Janus to adapt to temporal variations while maintaining resilience against transient outliers and measurement noise.
\begin{algorithm}
\caption{Dynamic Resource Scheduling in Janus}
\begin{algorithmic}[1]
\STATE {\bf Input:} service nodes set $\mathcal{N},$ flow-node set $\mathcal F_n,$ allocable pods budget $X,$ queue weight vector $(w_1, w_2, w_3)$, iteration times $m$, loss threshold $\xi$, time step $t$, time window $d$, 
temporal factors $\{\alpha_n^f\}_{n \in \mathcal{N}, f \in \mathcal{F}}$
\STATE {\bf Performance Monitoring:} 
$$\{l_n^f(t)\}_{n\in\mathcal N, f \in \mathcal{F}}, \{v_f(t), g_f(t)\}_{f\in\mathcal F},$$ where $l_n^f(t)$ represents the average latency, $v_f(t)$ and $g_f(t)$ represent the averaged latency SLA violation and tail latency SLA violation.

\STATE {\bf Evolution Trend Incorporation:}
    \IF{$t \geq 2$}
        \STATE \quad $h_n^f(t+1) = l_n^f(t) + \alpha_n^f \big(l_n^f(t) - l_n^f(t-1)\big)$
    \ELSE
        \STATE \quad $h_n^f(t+1) = l_n^f(t)$
    \ENDIF

\STATE {\bf Queue Load Estimation:} 
\STATE estimate queue length using Eq.(\ref{queue estimation}).
\STATE {\bf Queue Balancing Allocation:} 
\STATE compute the initial allocation
\begin{align}
x_{n}(t) = \left\lfloor \frac{\hat q_{n}(t)}{\sum_{n\in \mathcal N} \hat q_{n}(t)} \cdot X \right\rfloor.
\end{align}
Allocate the remaining pods $r(t) := X - \sum_{n \in \mathcal{N}} x_{n}(t)$ (if exist, i.e., $r(t)>0$) according to the probability distribution$\{\hat q_{n}(t)/\sum_{n\in \mathcal N} \hat q_{n}(t)\}_n.$  
\STATE {\bf Execute Pod Reallocation} based on $\{x_n(t)\}_{n \in \mathcal{N}}$.
\STATE {\bf Temporal Factor Update:}
\IF{$t \geq 2$}
\STATE {Z-score Normalization using Eq.\eqref{normalized featured latency} and Eq.\eqref{normalized observed latency}.}

\STATE \textbf{Adaptive Optimization with Adam:}
\FOR{$i = 1$ \TO $m$}
    \STATE Compute loss with Eq.\eqref{adam loss}.
    \STATE Update temporal factor using Adam optimizer:
    \[ \alpha_n^f(t+1) \leftarrow \alpha_n^f(t) - \eta \cdot \hat{v}_i / (\sqrt{\hat{s}_i} + \varepsilon). \]
    \IF{$L_n^f(t) \leq \xi$}
    \STATE break
    \ENDIF
\ENDFOR
\ENDIF
\end{algorithmic}
\label{algorithm resource scheduling algorithm}
\end{algorithm}





\begin{figure*}[ht]
    \centering
    \includegraphics[width=1\linewidth]{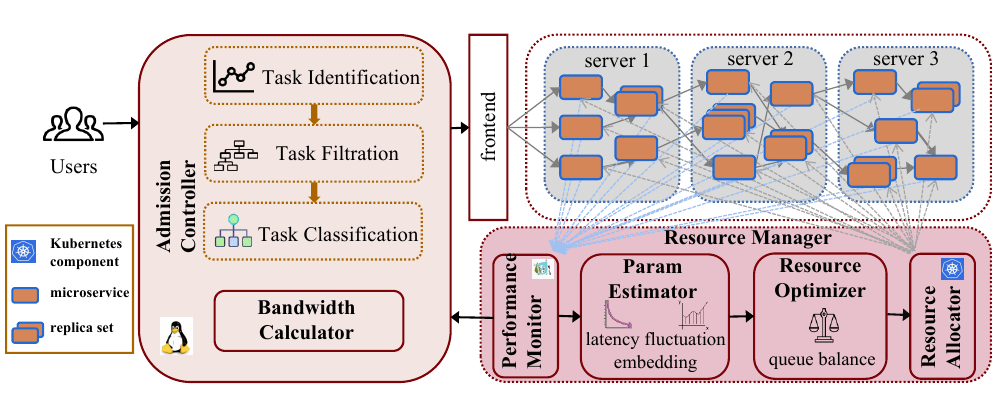}
    \caption{System overview of Janus.}
    \label{fig:overview}
\end{figure*}

%% file: arxiv-SystemDesignandImplementation.tex
\section{System Design} 

In this section, we elaborate on the design of Janus,
whose system architecture is illustrated in Fig.~\ref{fig:overview}. 
Janus deploys the admission controller in the Linux kernel, i.e., at the network layer, to provide fast, service-transparent request-level control before packets enter application-level queues. 
We also explored higher-layer implementations, but doing so introduced \textit{second-level} sending latency and made the controller itself a bottleneck. 
The controller rate-limits incoming requests by dynamically allocating bandwidth according to the classical NUM framework proposed in Sec.\ref{sec: Throughput Utility Function Maximization}. 
The resource manager determines resource configurations using the queue-balancing allocation in Sec.~\ref{sec: Queue-Balancing based Resource Optimization}, with an adaptive Adam optimizer for fine-grained, latency-aware adjustment. 

Accordingly, the request end-to-end latency is decomposed into two components: \textit{external queueing latency}, defined as the time packets spend waiting in the admission buffer before entering the microservice system, and \textit{in-system latency}, defined as the time requests propagate through the service chain from the \texttt{frontend} to its destination.




\subsection{Admission Controller}
The admission controller serves as a pre-frontend gatekeeper. 
It must accurately discern and classify incoming traffic while ensuring coherent operational actions to guarantee low-magnitude 
external queueing latency compared to the overall end-to-end latency.
The design of the admission controller is governed by
the following principles: 
\begin{itemize}
 \item \textbf{Microsecond-level latency overhead:}
The packet processing pipeline must achieve microsecond-level latency to prevent the admission controller from emerging as the performance bottleneck. 
That is, the benchmark external queueing latency
should be comparable to the inherent dispatch-to-admission delay present even in the absence of admission control, thereby rendering it negligible in the computational model.
\item \textbf{Consistent action:}
The packet forwarding behavior of the admission control must be performed in a non-interruptible manner in order to satisfy the real-time and continuity requirements within the dynamic environments.
    \item \textbf{Accurate traffic classification:}
 The admission controller must precisely classify incoming requests to enable fine-grained rate limiting tailored to each type of request.
\end{itemize}

Considering the first two principles, we implement the admission controller within the Linux kernel,
leveraging Linux traffic control (tc) for scheduling. 
Unlike user-space rate limiters
such as Redis \cite{redis} or EnvoyFilter in Istio \cite{Istio}, Linux tc operates at the kernel level, thereby avoiding additional overhead and consistently maintaining queueing latency at the microsecond level. 
 The third principle requires admission controller to possess robust workload characterization capabilities to distinguish traffic among heterogeneous request types.
In alignment with this classification necessity, we utilize Hierarchical Token Bucket (HTB) queue discipline, which provides the necessary mechanism for accurate traffic classification and granular bandwidth adjustment. 
HTB combines token-based rate limiting with a flexible hierarchical structure,
making it well-suited 
for scenarios that require both guaranteed bandwidth and tolerance for temporary traffic bursts.

\begin{figure}[ht]
    \centering
    \includegraphics[width=0.6\linewidth]{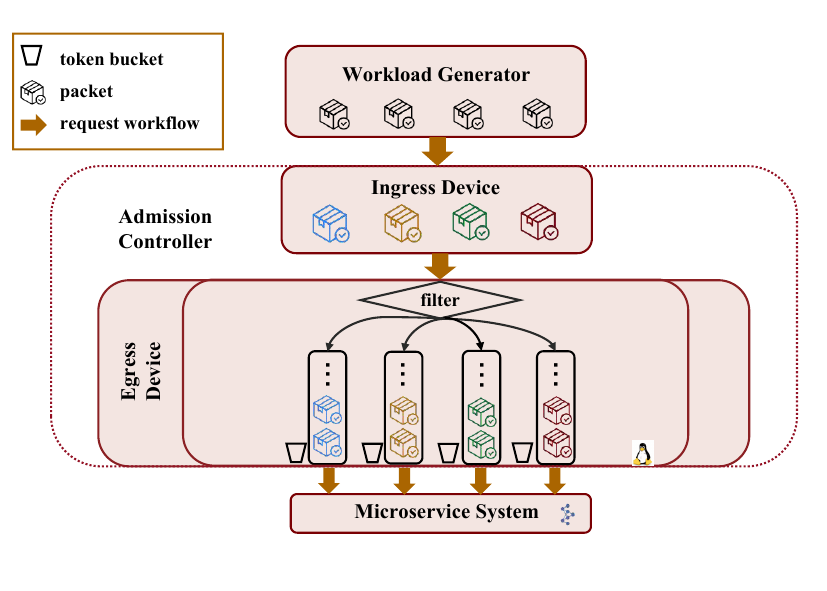}
    \caption{Architecture of the admission controller.}
    \label{fig:AdmissionController}
\end{figure}

HTB regulates bandwidth allocation through a token-based mechanism. Each class (whether a parent or a leaf) maintains its own token bucket to control packet transmission rate. Tokens are generated at a constant rate defined by the \textit{rate} parameter, which specifies the long-term average bandwidth available to the class, while \textit{ceil} represents the highest bandwidth limitation. The \textit{burst} parameter defines the instantaneous maximum allowable bandwidth, thereby allowing temporary traffic bursts beyond the guaranteed rate without packet drops.
A key feature of HTB is its support for hierarchical bandwidth borrowing. When a class does not fully utilize its allocated bandwidth, the unused capacity becomes available to its sibling or child classes. 
This ensures efficient use of aggregate bandwidth while maintaining fairness among different traffic classes, as well as flexible and dynamic resource distribution within the hierarchy. 

Fig.~\ref{fig:AdmissionController} shows the overview of Janus's admission controller. 
The  controller performs real-time traffic identification at the ingress device, where incoming packets are initially screened against predefined matching rules to filter out non-target requests.
The remaining target traffic is then classified into sub-queues, where packets belonging to the same request type are aggregated into dedicated admission queues.
By dynamically adjusting the available bandwidth, Janus precisely regulates the admitted rate for requests, thereby achieving fine-grained, flow-level traffic shaping.






To further prevent the queueing latency from becoming the performance bottleneck,
we implement a circuit-breaking mechanism within the admission controller. 
This mechanism monitors 
queueing latency in each time slot, and reverts the bandwidth to the predefined safe threshold $b_a^f$ when it detects severe congestion in the admission buffer.
Specifically, the circuit breaker is triggered when \textit{external queueing latency}$ \geq \rho*$\textit{in-system latency}. In our settings, $\rho = \frac{2}{3}$.
This operation balances aggressive admission and
ensures rapid mitigation of heavy packet throttling.

\subsection{Resource Manager}
The resource manager is responsible for translating real-time performance observations into dynamic resource provisioning decisions that align with evolving workload demands. 
It operates on telemetry data collected through Jaeger \cite{jaeger}, a distributed tracing infrastructure that 
captures fine-grained service-level traces across the microservice topology.
Leveraging collected data, the resource manager feeds latency feedback into a 
parameter optimizer that embeds time-evolving trends via an adaptive temporal incorporation factor.
This enhances the robustness of the resource predictions.
The resource estimator makes resource allocation decisions according to Algorithm~\ref{algorithm resource scheduling algorithm}, which absorbs historical latency trends as well as balances service queues. The decision is then enacted by the resource allocator, which interfaces with the Kubernetes cluster via its official Python client \cite{k8s_client} API to dynamically provision and scale computational instances at the container level, with the pod serving as the atomic
unit of scaling.

The admission controller and resource manager form a tightly coupled strategy that jointly regulates system performance under dynamic workloads. From a holistic system point of view, the integrated pipeline proceeds as follows: the incoming requests are first directed into the admission controller for traffic classification and subsequently for rate limiting. The admitted traffic induces observable \textit{in-system latency}, which is captured by Jaeger, and the captured data by Jaeger informs congestion signals and trend models.
Based on this feedback, the resource manager computes optimal resource configurations and the admission controller adjusts admitted rate dynamically, collectively enabling a resilient and adaptive, on-demand microservice system.
 






%% file: arxiv-Experiment.tex
\section{Experiment Evaluation}
\label{experiment}

\subsection{Experiment Settings}
\begin{figure}[t]
    \centering
    \includegraphics[width=1\linewidth]{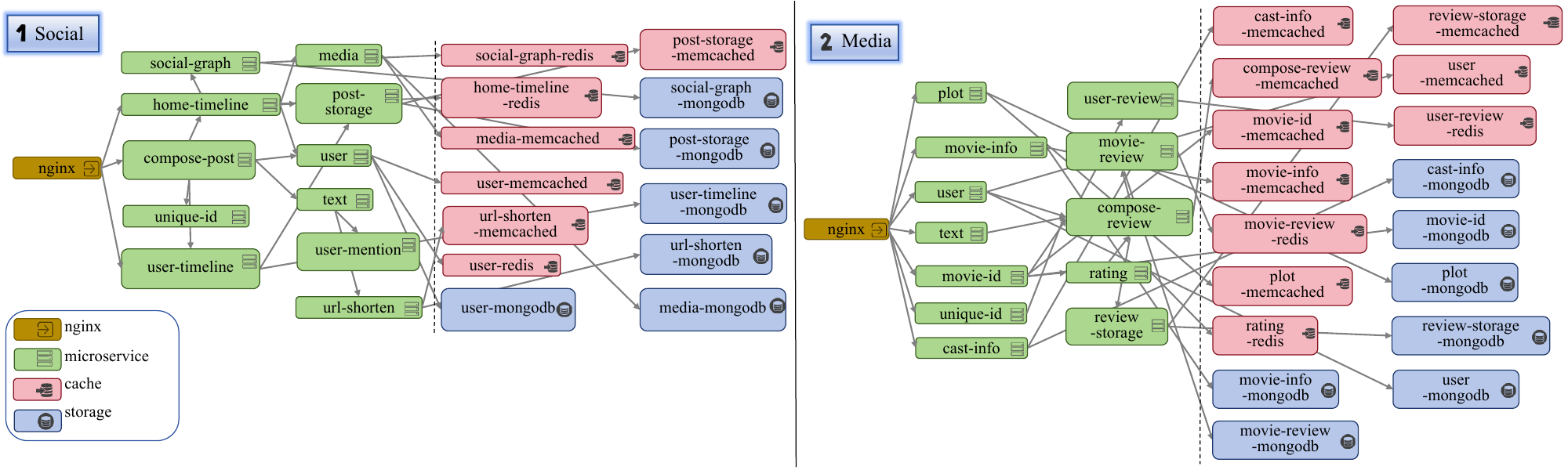}
    \caption{Network structure of SocialNetwork and MediaService illustrating microservice dependencies.
    }
    \label{fig:DAG}
\end{figure}

\begin{figure*}[ht]
    \centering
    \begin{subfigure}[b]{0.3\textwidth}
        \centering
        \textbf{    \includegraphics[width=\textwidth]{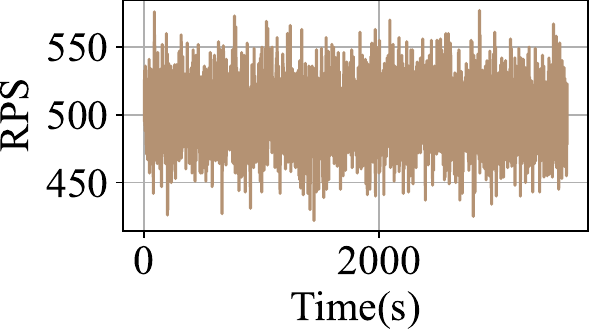}}
    \caption{Steady.}
    \label{fig:rps-stationary}
    \end{subfigure}
    \hfill
    \begin{subfigure}[b]{0.3\textwidth}
        \centering
        \textbf{    \includegraphics[width=\textwidth]{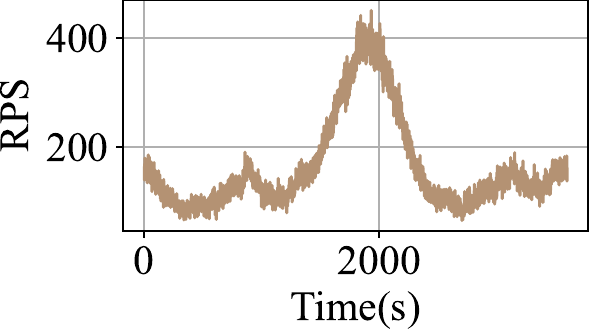}
    \caption{Bursty.}
    \label{fig:rps-bursty}}
    \end{subfigure}
    \hfill
    \begin{subfigure}[b]{0.3\textwidth}
        \centering
        \textbf{\includegraphics[width=\textwidth]{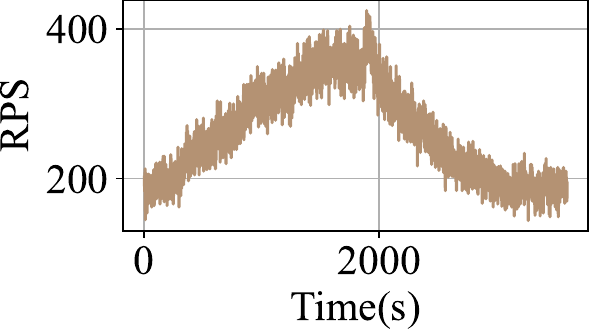}
    \caption{Diurnal.}
    \label{fig:rps-diurnal}}
    \end{subfigure}
    \caption{
    Various workload patterns captured in real-world scenarios. Each workload pattern is assessed under low, medium, and high RPS levels, respectively.}
    \label{fig:workload-rps}
\end{figure*}

We evaluate Janus on two real-world microservice applications from the widely-adopted DeathStarBench suite~\cite{GanZhaChe_19}: SocialNetwork and MediaService. Both benchmarks capture realistic service interactions over complex dependency graphs, modeling microservice networks representative of real-world deployments, with the corresponding service network topologies shown in Fig.~\ref{fig:DAG}. The SocialNetwork comprises 27 microservices, while the MediaService consists of 33 microservices, capturing complex dependency graphs and realistic service interactions. 
We set the SLA of SocialNetwork and MediaService to 200ms and 160ms, respectively.
We generate workload using wrk2~\cite{wrk2}, an open-source HTTP benchmarking tool designed for high-precision performance testing of web services. 
Our experiments are conducted under three representative workload patterns: steady, bursty, and diurnal, which are captured from real-world production traces \cite{autothrottle_24} and are illustrated in Fig.~\ref{fig:workload-rps}. 
We test each traffic pattern at low, medium, and high RPS levels to provide a comprehensive characterization of the algorithms.


We implement Janus on a  Kubernetes~\cite{Kubernetes} cluster with 272 CPU cores across four physical heterogeneous servers: 
Server $1$ has 96 CPU cores and 125GB RAM; Server $2$ has 104 CPU cores and 125GB RAM; Servers $3$ and $4$ each have 36 CPU cores and 251GB RAM. We study the following baselines. 

\noindent\textbf{Autothrottle~\cite{autothrottle_24}.} Autothrottle is a Vertical Pod Autoscaling (VPA)-based bi-level resource management framework for SLA-targeted microservices. It employs a global controller to set targets and a local manager to adjust CPU allocations, using CPU throttle ratios as the performance target.

\noindent \textbf{Erlang~\cite{erlang_24}.} 
Erlang employs an online learning based approach to iteratively identify and scale the most congested microservice. It aims to meet end-to-end latency targets with minimal resource utilization.

\noindent \textbf{HPA} and \textbf{Fast-HPA} \cite{hpa_k8s}. HPA is the default resource autoscaling mechanism in Kubernetes. It automatically adjusts the number of service replicas in response to workload variations, using CPU utilization as the signal metric. The default thresholds scale up and down containers when CPU utilization exceeds 60\% or falls below 30\% with a 30-second adjustment interval. To optimize \textbf{HPA}, we tune \textbf{HPA} by finding the best parameters, called \textbf{Fast-HPA}. 


\subsection{Performance Evaluation}

\begin{figure*}[h]
    \centering
    \begin{subfigure}[b]{0.48\textwidth}
        \centering
        \textbf{\includegraphics[width=\textwidth]{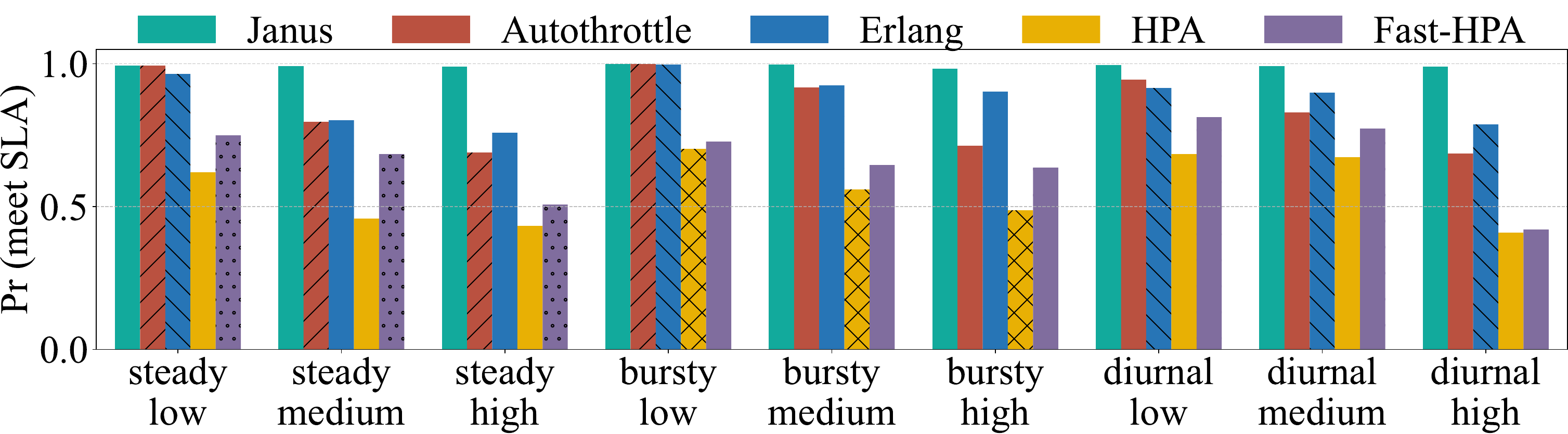}
    \caption{Probability of meeting SLA 
    }
    \label{fig: sla_social}}
    \end{subfigure}
    \hfill
    \begin{subfigure}[b]{0.48\textwidth}
        \centering
        \textbf{\includegraphics[width=\textwidth]{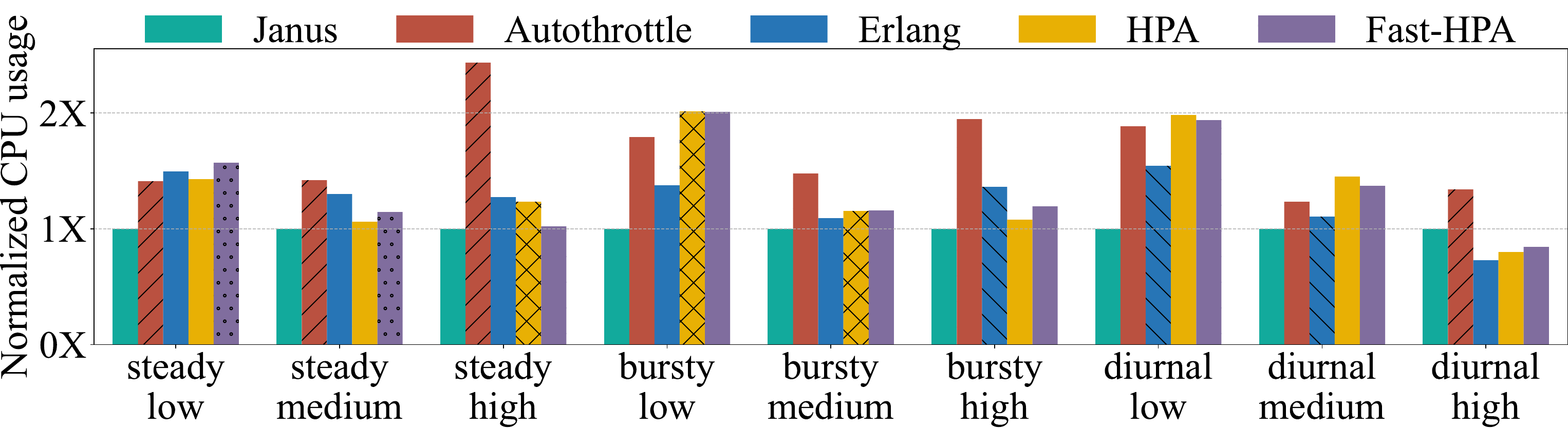}
    \caption{Normalized CPU usage
    }
    \label{fig: cpu_social}}
    \end{subfigure}
    \caption{Results of SocialNetwork under various workloads.}
\end{figure*}
\begin{figure*}[h]
    \centering
    \begin{subfigure}[b]{0.48\textwidth}
        \centering
        \textbf{\includegraphics[width=\textwidth]{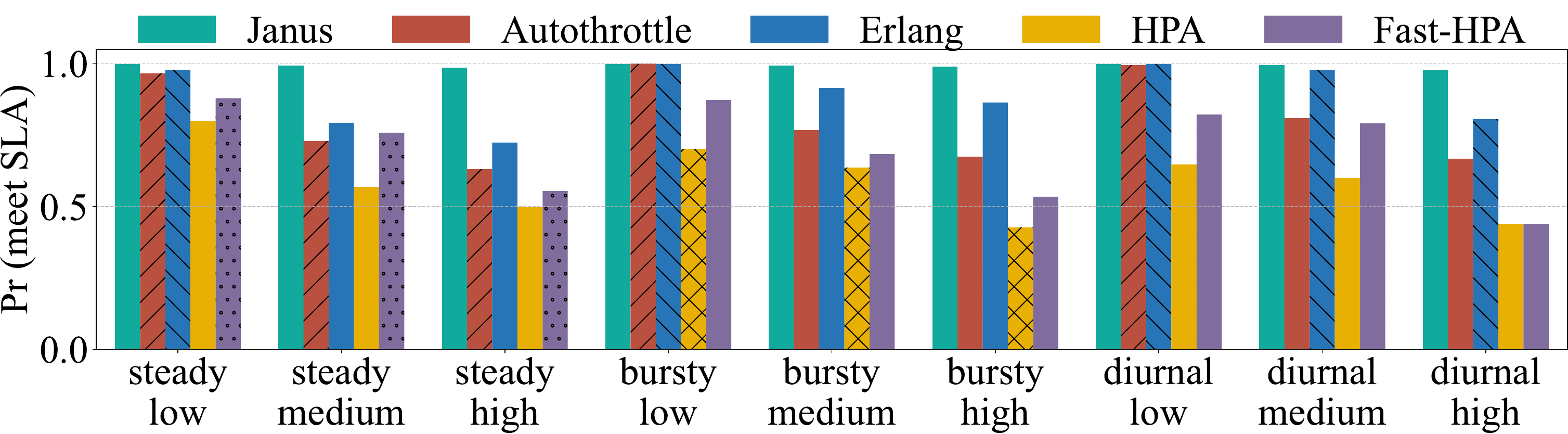}
    \caption{Probability of meeting SLA 
    }
    \label{fig: sla_media}}
    \end{subfigure}
    \hfill
    \begin{subfigure}[b]{0.48\textwidth}
        \centering
        \textbf{\includegraphics[width=\textwidth]{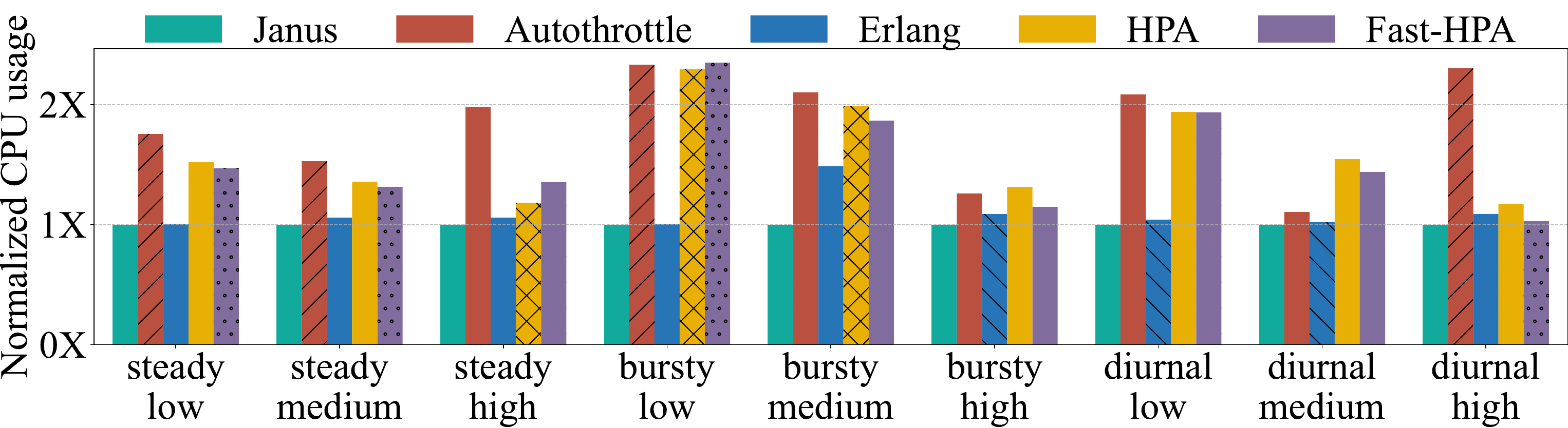}
    \caption{Normalized CPU usage
    }
    \label{fig: cpu_media}}
    \end{subfigure}
    \caption{Results of MediaService under various workloads.}
\end{figure*}

We present the SLA meet ratios and Janus-normalized CPU usage of SocialNetwork under varying workloads and RPS levels in Fig.~\ref{fig: sla_social} and Fig.~\ref{fig: cpu_social}. 
Compared to the baselines, Janus consistently maintains stable SLA adherence across all workload levels while consuming 5.60\%--58.90\% less CPU resources.
Fig.~\ref{fig: sla_media} and Fig.~\ref{fig: cpu_media} present the SLA and CPU usage comparison of the algorithms on the MediaService across various workloads and RPS levels. Janus reduces 
SLA violation by 38.46\%--100\%, while simultaneously yielding 1.87\%--57.07\% CPU savings compared with other approaches, where the 100\% reduction is achieved under low-workload conditions. 
These results collectively demonstrate that Janus exhibits superior performance across diverse workload scenarios.

This superiority of Janus stems directly from its proactive admission control mechanism, which regulates request inflow 
using \texttt{frontend} latency as a congestion indicator, as opposed to reacting to downstream resource saturation after the fact.
The advantage of Janus becomes particularly pronounced under high-load scenarios, where Janus reduces SLA violations by 63.03\%--99.77\% and saves 1.78\%--58.90\% more CPU resources than the baselines.

By mitigating system congestion pressure, Janus’s admission control enables the underlying resource manager to operate at peak efficiency with minimal provisioning. Consequently, Janus achieves higher latency guarantees despite lower CPU utilization.
In contrast, Autothrottle relies exclusively on aggressive resource provisioning—consumes the highest CPU capacity yet still fails to match Janus's SLA compliance under higher workloads. 
While Erlang leverages fine-grained offline training to derive resource configurations, its linear interpolation fails to yield an optimal provisioning policy.
HPA suffers catastrophic SLA violations under flash crowds, revealing the fundamental limitation of reactive resource-only scaling: HPA cannot respond to sudden traffic surges before queues build up, causing irreversible latency amplification. 
These observations underscore that raw resource allocation alone cannot compensate for uncontrolled request admission, as congestion occurs, additional capacity merely processes backlogged requests without resolving the underlying queueing bottleneck.

\begin{figure}[h]
    \centering
\includegraphics[width=0.4\linewidth]{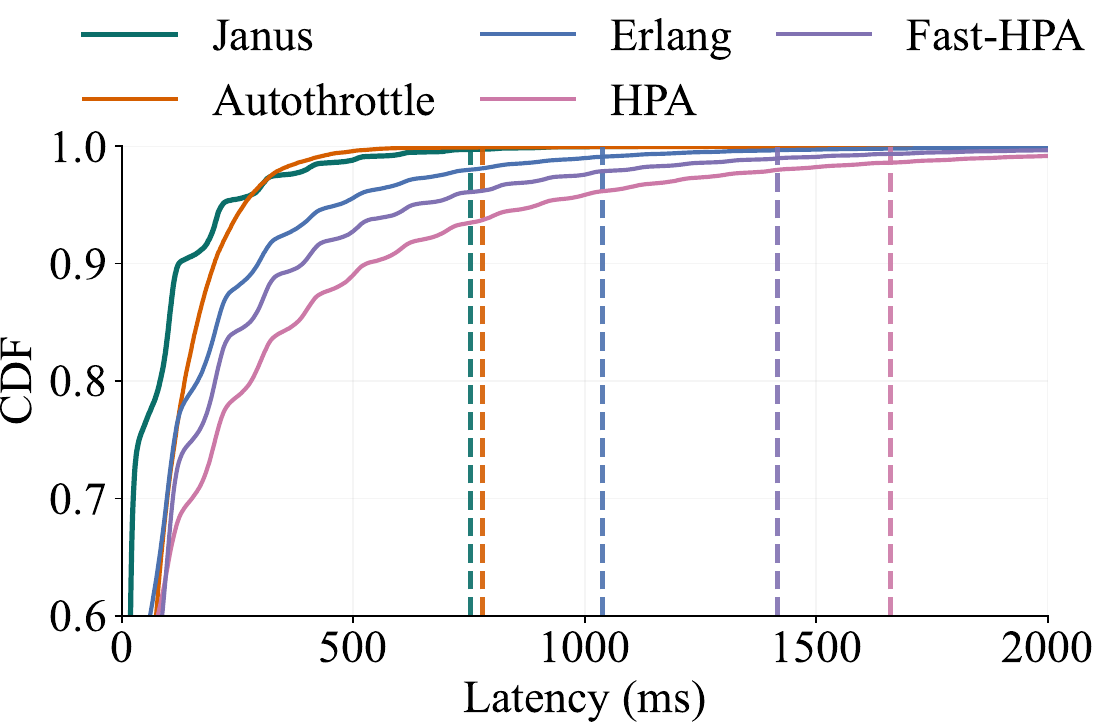}
    \caption{CDF of the latency-critical Post-Compose request in SocialNetwork under a heavy steady workload.
    }
\label{fig:steady_plus1000_cdf}
\end{figure}

To further characterize the performance under a high-workload pattern, we analyze the latency distribution of Post-Compose request, which is the longest in SocialNetwork and has the greatest
impact on overall latency.
Fig.~\ref{fig:steady_plus1000_cdf} illustrates the cumulative distribution function (CDF) of the latency-critical 
Post-Compose request, under a heavy steady workload, with the dashed vertical lines indicating the P90 tail latency of each method. 
Janus consistently achieves the lowest latency, with its CDF rising sharply at small latency values.
 In contrast, Autothrottle, Erlang, HPA, and Fast-HPA are shifted to the right, indicating that a substantial fraction of requests incur high latency due to persistent in-system congestion caused by uncontrolled request admission.
 These results demonstrate that Janus’s proactive admission control and latency-aware auto-scaling effectively reduce long-tail delays and stabilize latency for critical requests.

\begin{figure*}[h]
    \centering
    \begin{subfigure}[t]{0.49\textwidth}
        \centering
        \includegraphics[width=\textwidth]{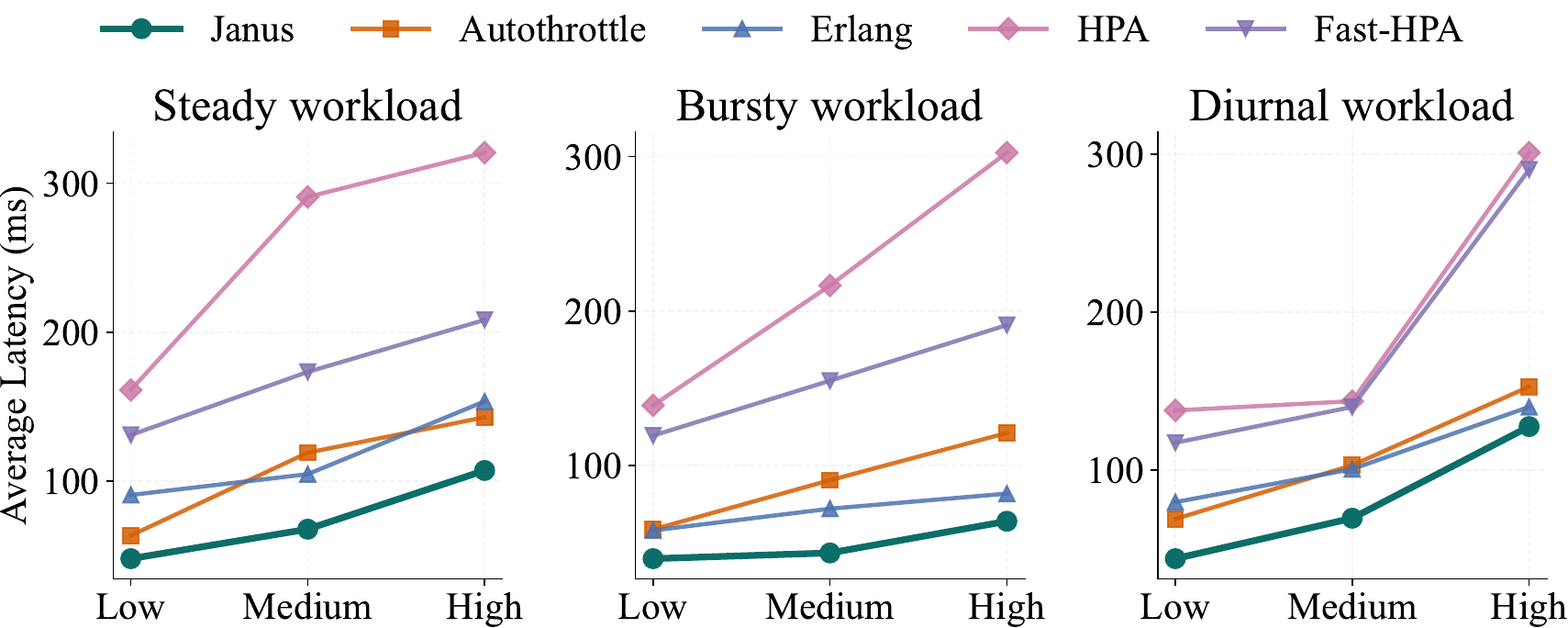}
        \caption{Average latency 
    of SocialNetwork.}
        \label{fig: latency-social}
    \end{subfigure}
\hfill\begin{subfigure}[t]{0.49\textwidth}
        \centering
        \includegraphics[width=\textwidth]{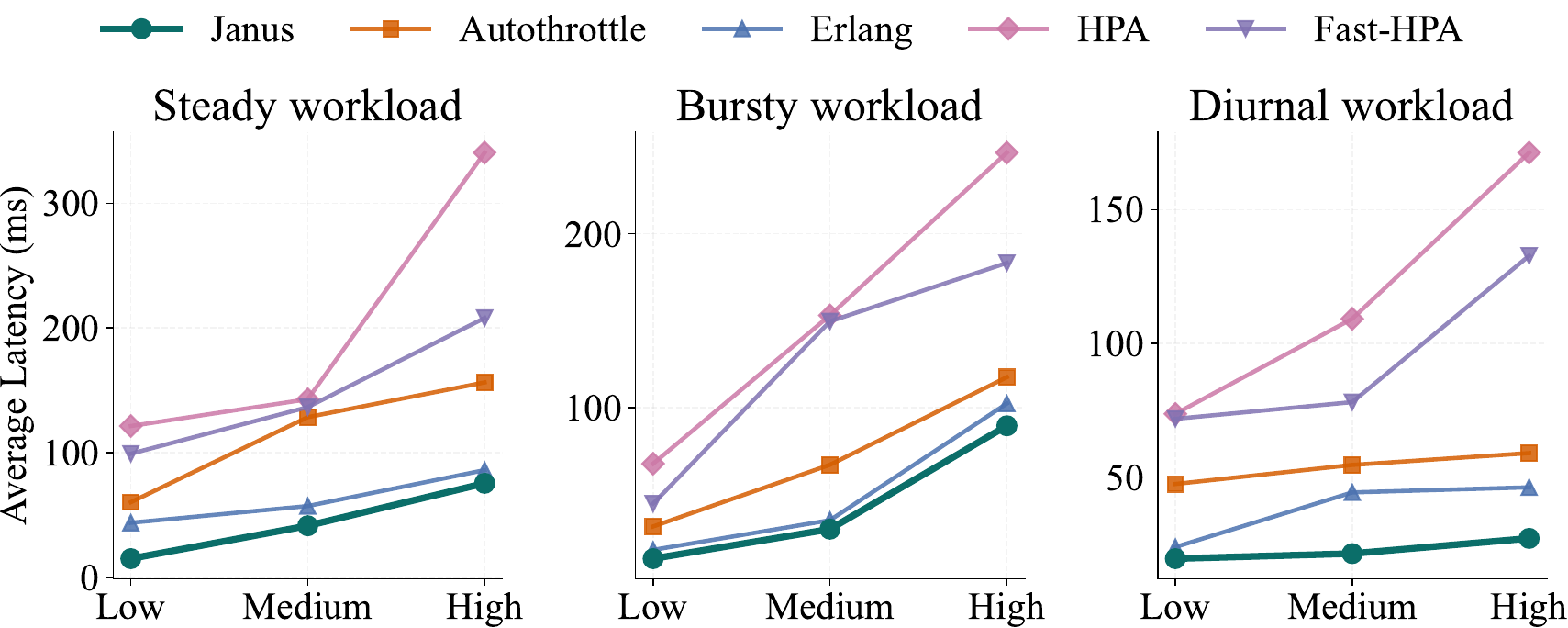}
        \caption{Average latency 
    of MediaService.}
        \label{fig: latency-media}
    \end{subfigure}
    \caption{End-to-end latency results.}
\end{figure*}

Fig.~\ref{fig: latency-social} and Fig.~\ref{fig: latency-media} plot the latency profiles of the five approaches across 
the three workload patterns at varying RPS levels.
Due to its limited sensitivity to workload dynamics, HPA suffers from a substantial latency escalation as the RPS level increases. While Fast-HPA improves responsiveness, it still lacks deep awareness of underlying workload patterns, leading to a latency growth gradient similar to HPA's under heavy diurnal workloads (Fig.~\ref{fig:rps-diurnal}).
In contrast, Janus, Autothrottle, and Erlang exhibit significantly more tempered latency growth. 
Crucially, Janus achieves the optimal latency performance, which we can attribute to its advanced admission control mechanism, its ability to absorb transient latency fluctuations via self-adaptive regulation, and its core scheduling mechanism that balances queues based on real-time demand.
\begin{figure*}[h]
    \centering
    \begin{subfigure}[b]{0.3\textwidth}
        \centering
        \textbf{    \includegraphics[width=\textwidth]{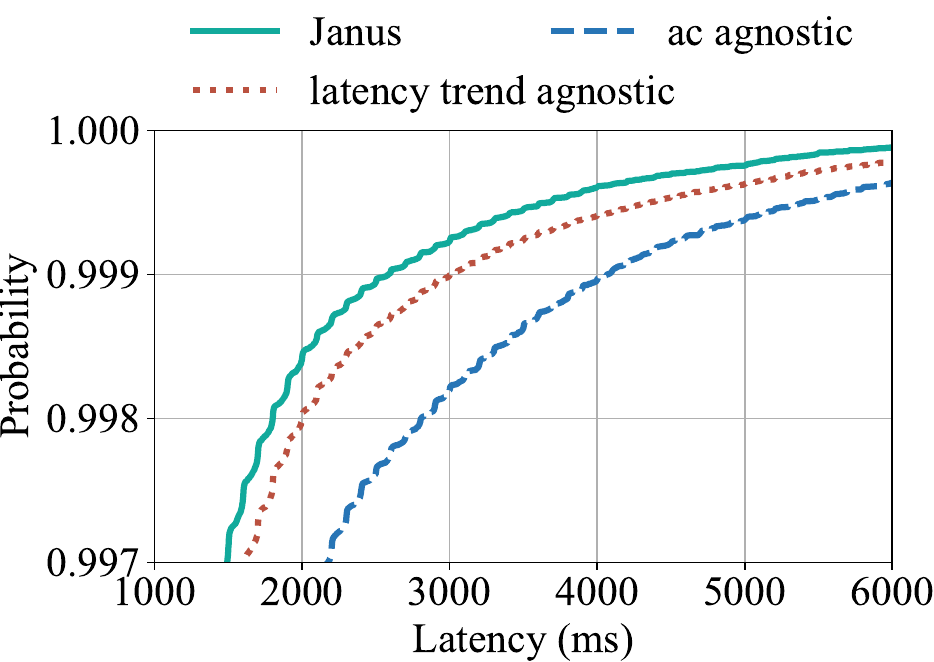}}
    \caption{
    Results of the ablation study of Janus.
    }
    \label{fig:ablation}
    \end{subfigure}
    \hfill
    \begin{subfigure}[b]{0.3\textwidth}
        \centering
        \textbf{    \includegraphics[width=\textwidth]{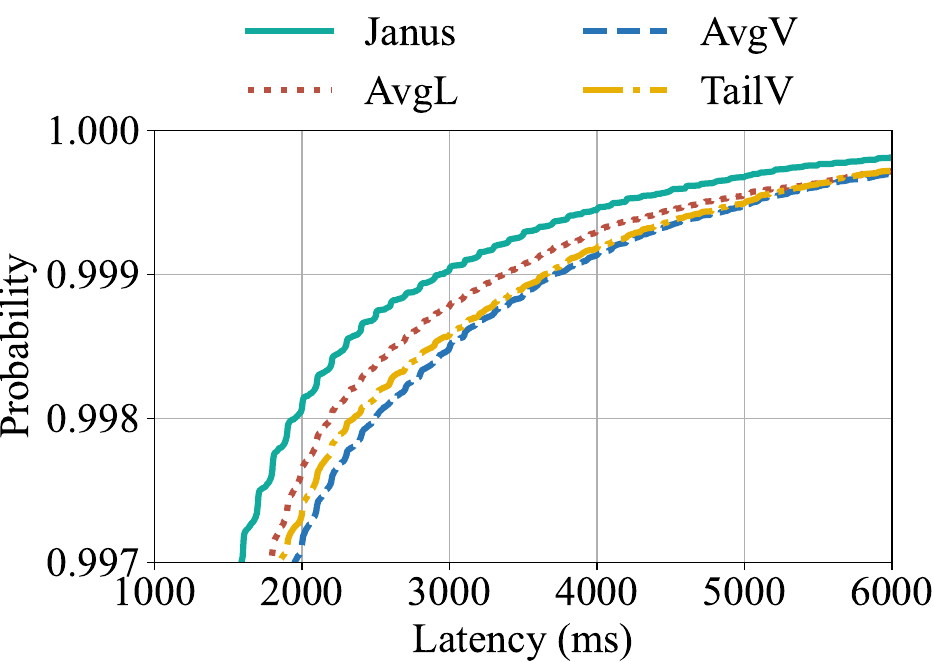}
    \caption{
    Single-metric for queue estimation.
    }
    \label{fig:ablation-1}}
    \end{subfigure}
    \hfill
    \begin{subfigure}[b]{0.3\textwidth}
\centering
        \textbf{\includegraphics[width=\textwidth]{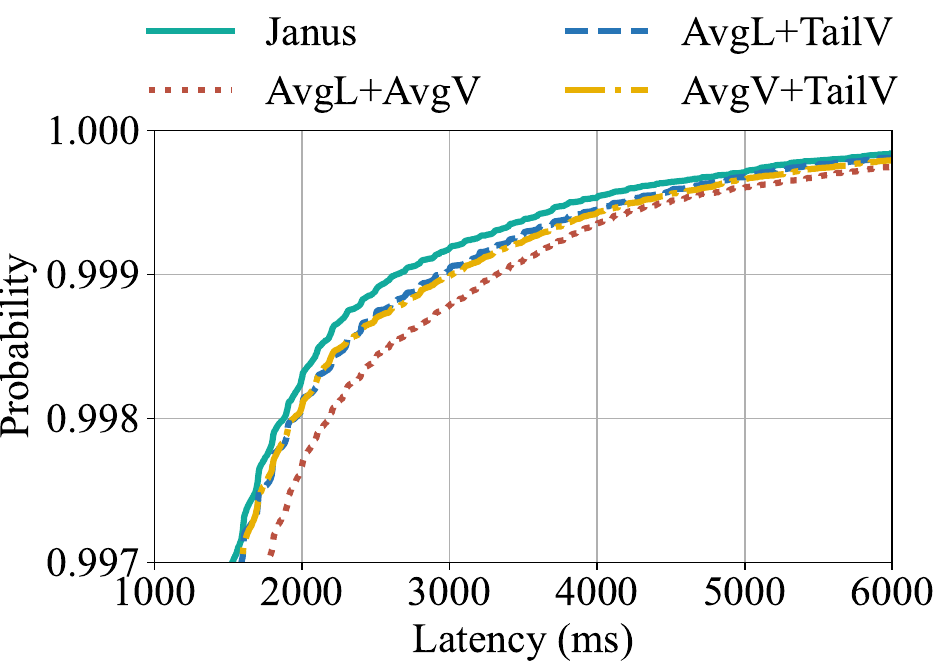}
    \caption{
    Two metrics for queue estimation.
    }
    \label{fig:ablation-2}}
    \end{subfigure}
    \caption{
    End-to-end latency distribution of ablation study.}
    \label{fig:rps}
\end{figure*}
\subsection{Ablation Study}
This subsection presents ablation studies designed to validate two core designs of Janus: 

\noindent 1) the necessity of jointly optimizing admission control and latency trend-aware resource allocation;

\noindent 2) the effectiveness of the tri-metric strategy for queue estimation.


\subsubsection{The necessity of joint optimization.}
Fig.~\ref{fig:ablation} presents the cumulative distribution function (CDF) of end-to-end latency under three configurations: the Janus framework, 
latency-trend-agnostic (i.e., $\alpha_n^f(t)=0$ for all $n,f,t$), and admission-control-agnostic.
The result demonstrates that Janus's integrated mechanism, which combines admission control and recent trend fluctuation,
achieves optimal performance. This comes from the complementary roles of each component within the control loop.
The admission controller alleviates system congestion, thus minimizing resource fragmentation and preserving CPU cycles for SLA-critical requests rather than wasting resources on system blocking.
Simultaneously, the temporal trend-aware mechanism enhances resource allocation rationality by modeling short-term latency dynamics through an adaptive factor. This eliminates the prolonged stabilization period typically required to recover from severe SLA violations. Admission control without temporal awareness reacts too late to prevent latency spikes,
while
the absence of admission control fails to address the root cause of overload.

\subsubsection{Latency and SLA violation are indispensable for queue estimation.}
Janus incorporates average latency, average SLA violation rate, and tail SLA violation rate for queue estimation. We denote them as AvgL, AvgV, and TailV, respectively.
Fig.~\ref{fig:ablation-1} and Fig.~\ref{fig:ablation-2} present the latency CDFs under various ablated 
configurations. 
Fig.~\ref{fig:ablation-1} presents the experimental results retaining a single metric, while Fig.~\ref{fig:ablation-2} demonstrates the outcomes with two metrics preserved.
The results clearly demonstrate that our model, which combines the three metrics,
achieves the best performance, significantly outperforming all variants with one or two metrics removed.

The tripartite queue estimation of Janus operates through complementary mechanisms that collectively capture the multidimensional nature of queue fluctuations and environment dynamics.
Average latency 
directly reflects the service-level processing efficiency, serving as a leading indicator of queue accumulation when load increases.
Average SLA violation rate introduces an application-level perspective by quantifying agreement deviations. This overall performance assessment is more sensitive to progressive performance degradation than the tail SLA violation, which acts as the extreme detector to capture long-tail latencies and identify saturated services for which capacity fails to handle the overloaded requests. 

\subsection{Feasibility of Admission Control}

\begin{figure}[h]
    \centering
    \includegraphics[width=0.5\linewidth]{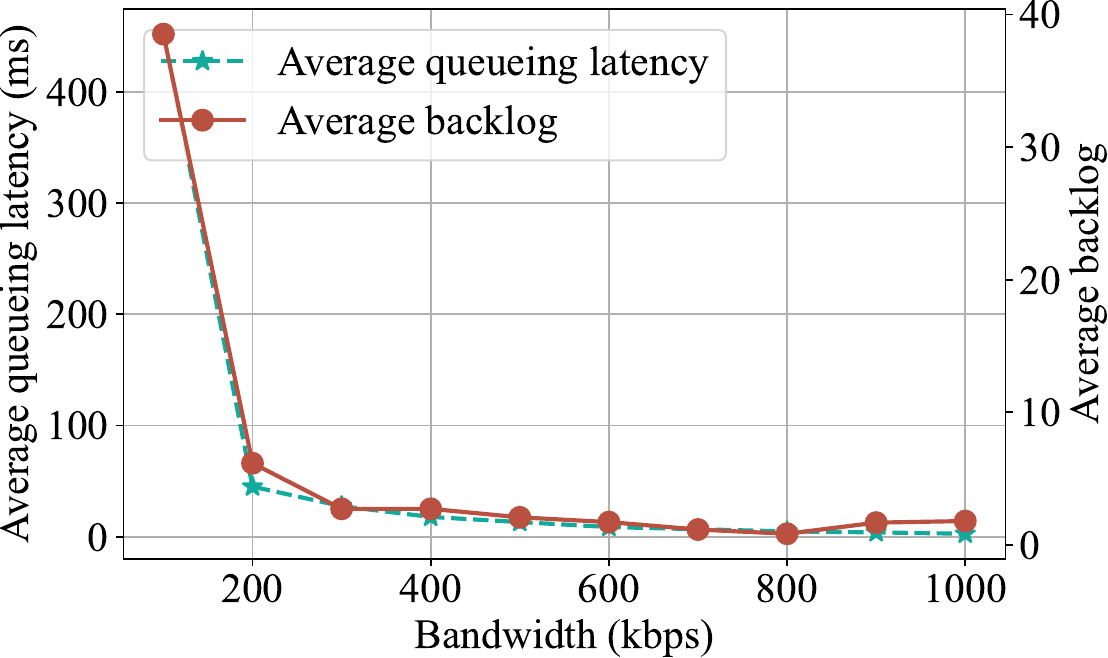}
    \caption{Queueing latency and backlog 
    of Post-Compose request under different bandwidth allocations.
    }
    \label{fig: latency_backlog}
\end{figure}

The feasibility of the admission control mechanism is of great concern. We argue that our design ensures finite queueing latency and long-term queue stability as evidenced by Fig.~\ref{fig: latency_backlog}, 
an example that illustrates the interplay 
between the allocated bandwidth, 
queueing latency, and 
packet backlog.
We conduct five experiments for each data point and take the average value.
The result reveals that consistently increasing the provisioned bandwidth reduces queueing latency at varying degrees.
At low bandwidth capacities, i.e., below 300kbps, the queueing latency remains excessive even though the backlog is bounded. Once the bandwidth surpasses 300 kbps, the backlog stabilizes within a narrow range, and the queueing latency reduces to an acceptable interval.
Therefore, we set 300~kbps as the minimum bandwidth allocation for this request, ensuring bounded queueing latency and queue stability; the resulting backlog remains on the order of only tens of packets, ensuring that no buffer overflow occurs.


Importantly, Janus employs traffic pacing rather than request
shedding. When a large number of requests arrive simultaneously,
admitting them directly into the microservice system can cause
excessive queue buildup and resource contention, thereby
degrading the effective request-processing capacity.
Instead of discarding excessive requests, Janus temporarily
buffers incoming packets at the \textbf{\textit{pre-ingress}}
admission controller and gradually releases them into the
microservice system.
As shown in Fig.~\ref{fig: latency_backlog}, both the
admission-buffer backlog and external queueing latency remain
consistently low within the selected bandwidth range.
Together, these observations indicate that the buffered requests
can be promptly forwarded without persistent queue accumulation
or significant additional waiting time under the evaluated workload.
By smoothing transient traffic bursts, Janus prevents excessive
requests from simultaneously entering the system, thereby
alleviating internal congestion and avoiding the degradation
of processing efficiency caused by request overload, rather
than relying on request shedding.

Moreover, to prevent queueing latency from becoming a performance bottleneck, the initial bandwidth allocated upon triggering admission control is provisioned not too small, thereby ensuring a bounded queueing latency.
This validates the feasibility of our proactive admission control, 
which strategically paces traffic by introducing minimal per-packet delays.
This pacing, in turn, optimizes downstream scheduling and processing, and subsequently yields substantial gains in end-to-end performance and system efficiency.
It's important to note that different request types exhibit divergent sensitivities to bandwidth because of their heterogeneity properties.
To enable precise flow control, we conducted prior profiling to characterize the relationship between queueing latency/backlog and available bandwidth for each request category independently. This profiling is lightweight and performed only once, as this relationship for each request type remains stable under the same deployment configuration.

\begin{figure}[h]
\centering\includegraphics[width=0.7\linewidth]{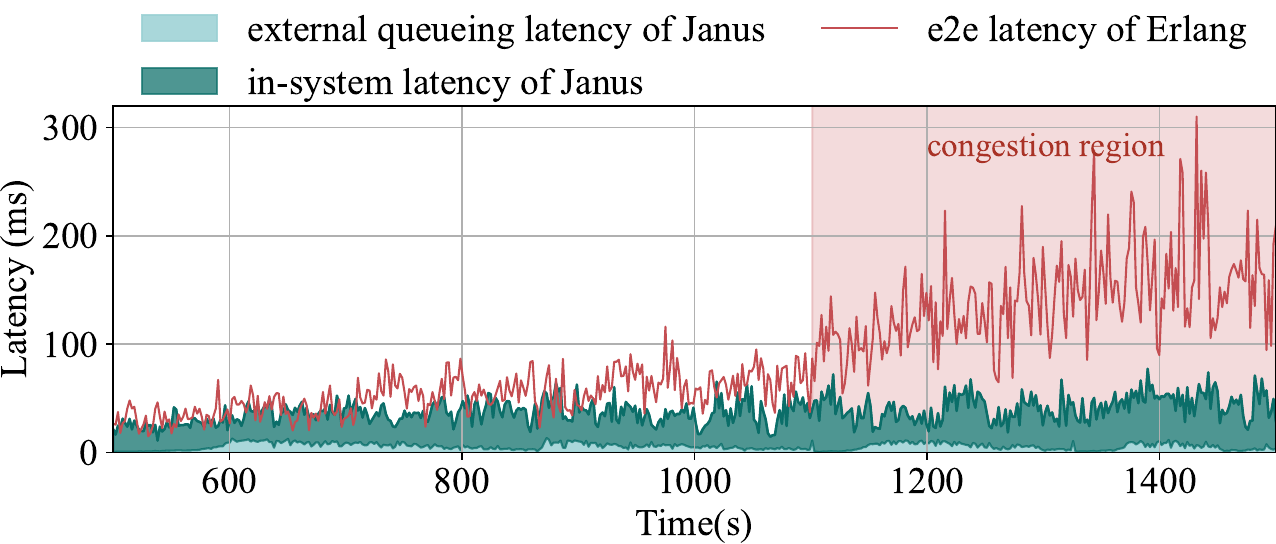}
    \caption{
    Admission control efficiently reduces 
    latency.}
    \label{fig: jaeger_ac_dis-diurnal_high_user}
\end{figure}
\subsection{Effectiveness of Admission Control}
Janus decomposes end-to-end latency into two components: {\it external queueing latency} and {\it in-system latency}. {\it External queueing latency} refers to the delay incurred by requests buffered at the admission controller before entering the microservice system, while {\it in-system latency} captures the time spent processing requests within the service graph. In the absence of admission control, external queueing latency is effectively zero, and the in-system latency directly determines the end-to-end latency. The central question underlying admission control is therefore whether introducing a small, controlled external queueing delay can reduce overall end-to-end latency by preventing excessive in-system congestion. Fig.~\ref{fig: jaeger_ac_dis-diurnal_high_user} answers this question affirmatively. It compares the end-to-end latency of Janus with an admission-control-agnostic baseline.
Despite incurring a modest queueing delay at the admission controller, Janus substantially lowers end-to-end latency by stabilizing in-system processing and preventing queue buildup within the microservice graph.

Specifically in Fig.~\ref{fig: jaeger_ac_dis-diurnal_high_user}, by intercepting requests in a pre-ingress buffer and regulating their release via dynamic bandwidth control, Janus stabilizes long-term latency, suppresses large latency oscillations, and significantly reduces extreme tail latencies. In contrast, Erlang experiences rapidly escalating latency and severe latency fluctuations (as shown in the red shaded region) due to uncontrolled request admission and intensified in-system contention.
These results indicate that admission control alleviates internal resource contention by smoothing traffic bursts, preventing microservice components from being overwhelmed, and thus achieving sustained high efficiency.
\subsection{Congestion Mitigation}
\begin{figure}[ht]
    \centering
    \includegraphics[width=0.9\linewidth]{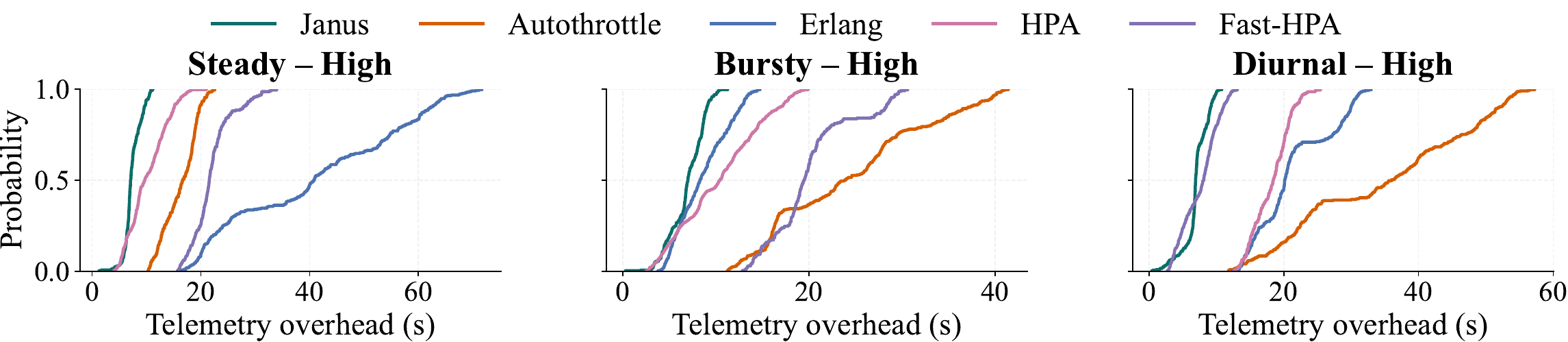}
    \caption{
    CDF of the telemetry overhead in SocialNetwork under heavy workload patterns.
    }
    \label{fig: jaeger_social}
\end{figure}

In addition to SLA violations and request latency, telemetry overhead serves as a complementary metric for evaluating network congestion.
Jaeger
handles sampling and collects traces through dedicated channels that remain largely isolated from application processing threads.
In light workload scenarios, the delay of Jaeger trace collection is primarily influenced by the number of pods, where frequent pod creation or termination leads to fluctuations in telemetry overhead. 
As system congestion intensifies, the congestion itself becomes the dominant factor determining collection latency. 
In such states, telemetry overhead can serve as an effective proxy metric for characterizing the degree of system congestion.
Fig.~\ref{fig: jaeger_social} presents the CDFs of Jaeger telemetry overhead under heavy workloads. 
Compared to baselines, Janus significantly concentrates telemetry overhead in the low-latency region across all heavy workload scenarios, 
providing empirical evidence of its superior congestion mitigation capability. 
Erlang, HPA, and Fast-HPA 
remain consistently right-shifted relative to Janus due to uncontrolled request admission and persistent in-system congestion.
Autothrottle exhibits substantially larger telemetry overhead, especially under bursty and diurnal workloads, suggesting that its vertical scaling strategy amplifies contention along service paths.

%% file: arxiv-RelatedWork.tex
\section{Related Work}
\textbf{Microservice Autoscaling.}
Existing literature primarily focuses on optimizing resource efficiency and performance optimization via diverse approaches.
Erlang~\cite{erlang_24} scales the virtual machines based on a multi-armed bandit algorithm. GIRP~\cite{YuanWangFu_25} employs Deep Reinforcement Learning (DRL) methods to optimize replica autoscaling and power efficiency. 
To navigate the complexities 
of shared infrastructures, Erms~\cite{erms_22} profiles latency targets for shared microservices in the complicated dependency graph. KOSMOS~\cite{KOSMOS_21} presents an integrated HPA and VPA autoscaler within Kubernetes environments.
VPA-oriented methods are also widely used in various works for metric profiling and further resource scheduling, such as \cite{autothrottle_24, sinan-asplos2021, DeepScaling_24, RatGouGov_19}. 
~\cite{ShiZhaTon_23, erms_22, Derm_24, MenSonTon_23} heavily rely on the knowledge of inter-microservice dependencies, which
necessitates non-trivial, fine-grained decomposition from complex cloud-native systems. 

\textbf{Admission Control.}
Admission control has been studied in a broad range of topics, such as real-time databases~\cite{Bestavros_97, WanCaiQia_21, ChaNupTri},
communication networks~\cite{ MaiHieGer_22, JiaLiWu_25}, and cloud computing~\cite{ AbbFawSha_22, PokHaiCri_20, Kerveros_23}. 
In microservices, 
DAGOR~\cite{ZhouChenLin_18} utilizes priority-based admission control with business and user priorities, coupled with collaborative threshold adjustments between services to effectively mitigate overload while maintaining fairness and efficiency.
Rajomon~\cite{Rajomon_25} introduces a market-based overload control system that uses end-to-end distributed tokens and per-interface price tables to coordinate rate-limiting and load shedding across decentralized microservice graphs. 
TopFull~\cite{TopFull_24} performs API-wise load control at the entry point and employs an RL-based rate controller to maximize goodput while respecting SLA. However, these works rely on load shedding for overload control, incurring direct throughput loss.


\textbf{Load Balance.}
Load balance is critical for the scalability of cloud networks~\cite{Hermes_sigcomm25, Albatross_sigcomm25}.
There are a variety of resource-scheduling works in microservices based on load balancing~\cite{ NhaGaoWoo_24}. Many works study this topic from a scheduling and placement viewpoint.
Beyond microservices, queue-aware cloud scheduling approaches also integrate queueing models with load balancing~\cite{ ShaMigKum_21}.
Janus focuses on adaptive proportional allocation to achieve  fine-grained, online load balance and is demand-aware of the real-time system state.

\section{Conclusion}
This paper presents Janus, a lightweight, adaptive resource manager
that co-designs admission control and dynamic resource allocation within a unified, latency-driven framework inspired by NUM. 
By deploying Linux kernel-level admission control and demand-aware resource provisioning, Janus simultaneously optimizes end-to-end performance without sacrificing throughput while effectively mitigating system congestion. 
Janus achieves up to 100\% SLA compliance and reduces CPU usage by up to 58.90\% compared with baselines, outperforming existing approaches in both overload resilience and response consistency across dynamic networks in cloud-native systems.

\appendix
\section{Performance under Heavy Workloads}
\begin{figure*}[h]
    \centering

    \begin{subfigure}[h]{0.45\textwidth}
        \centering
        \includegraphics[width=\linewidth]{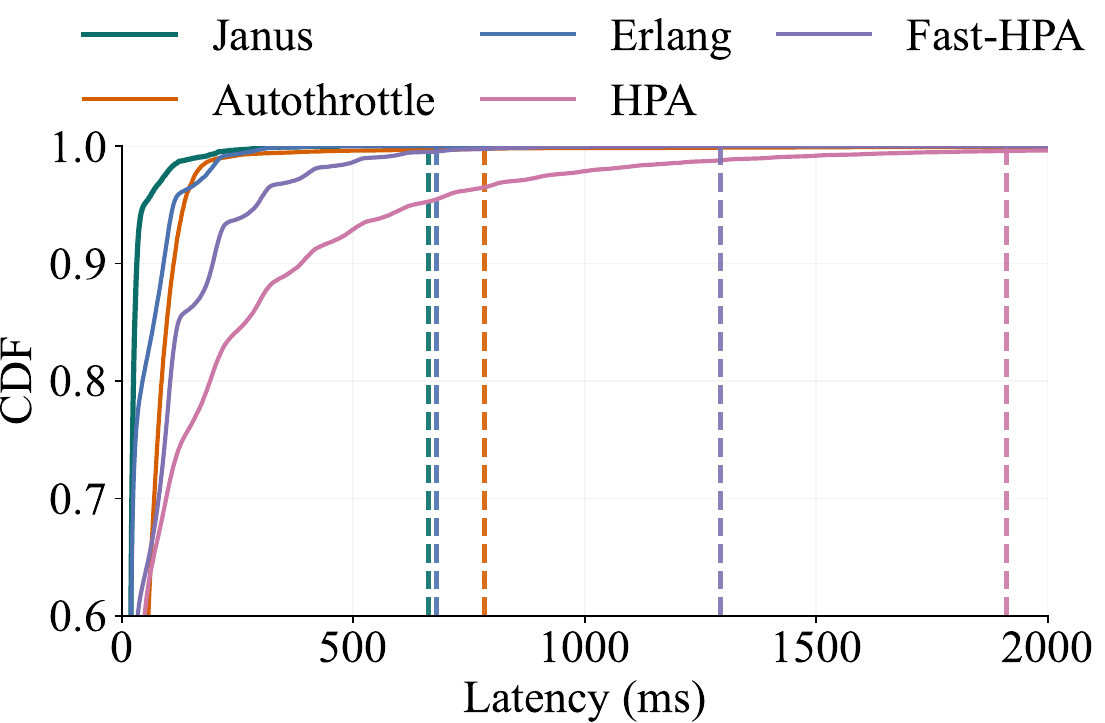}
        \caption{CDF of 
        the 
        Post-Compose request in SocialNetwork under a heavy bursty workload.}
        \label{fig: bursty1000_0513_post_cdf}
    \end{subfigure}
    \hfill
    \begin{subfigure}[h]{0.45\textwidth}
        \centering
        \includegraphics[width=\linewidth]{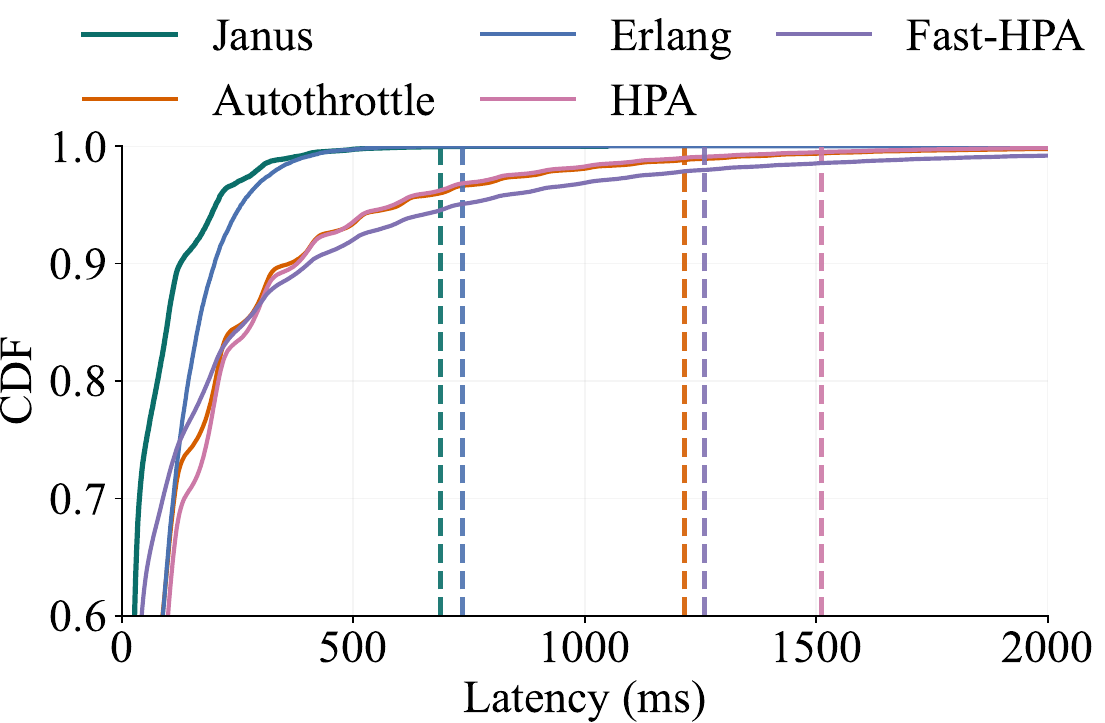}
        \caption{CDF of 
        the 
        Post-Compose request in SocialNetwork under a heavy diurnal workload.}
        \label{fig: diurnal1000_0513_post_cdf}
    \end{subfigure}
    \caption{Latency CDF of the latency-critical Post-Compose request in SocialNetwork under heavy workloads.}
\end{figure*}

\begin{figure*}[h]
    \centering
    \begin{subfigure}[h]{0.32\textwidth}
        \centering
        \includegraphics[width=\linewidth]{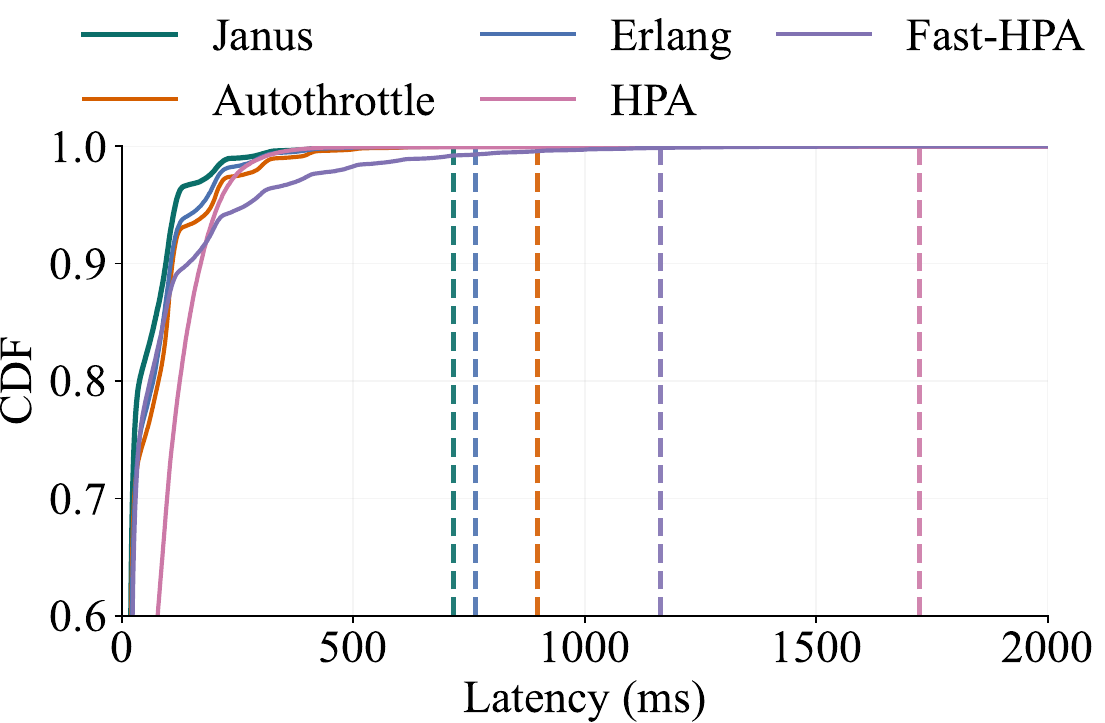}
        \caption{CDF of the 
        Compose-Review request in MediaService under a heavy steady workload.}
        \label{fig: media_steady1000_0513_post_cdf}
    \end{subfigure}
    \hfill
    \begin{subfigure}[h]{0.32\textwidth}
        \centering
        \includegraphics[width=\linewidth]{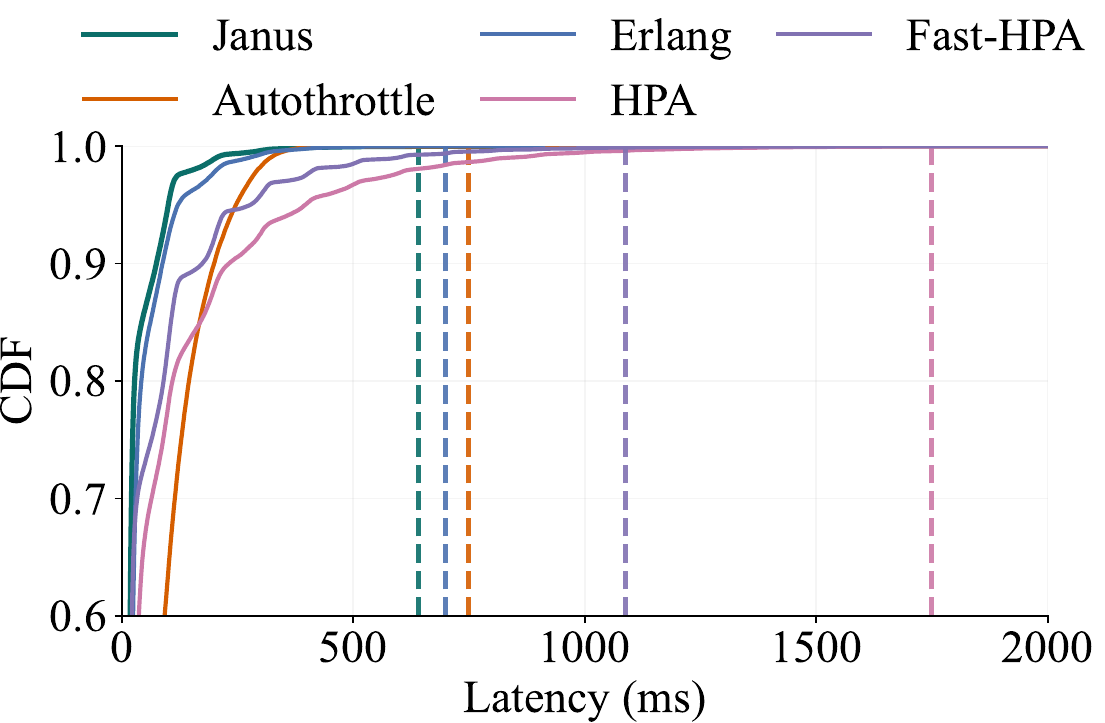}
        \caption{CDF of the 
        Compose-Review request in MediaService under a heavy bursty workload.}
        \label{fig: media_bursty1000_0513_post_cdf}
    \end{subfigure}
    \hfill
    \begin{subfigure}[h]{0.32\textwidth}
        \centering
        \includegraphics[width=\linewidth]{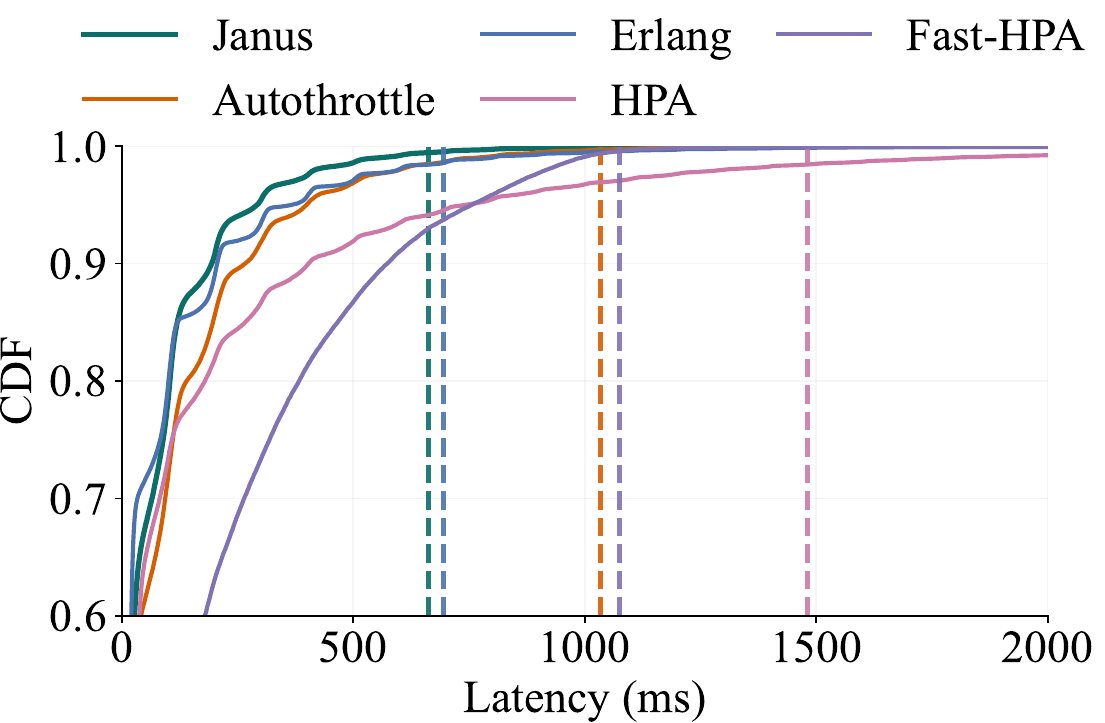}
        \caption{CDF of the 
        Compose-Review request in MediaService under a heavy diurnal workload.}
        \label{fig: media_diurnal1000_0513_post_cdf}
    \end{subfigure}
    \caption{Latency CDF of the latency-critical Compose-Review request in MediaService under heavy workloads.}
    \label{fig: media_heavy_workload_cdf}
\end{figure*}

To focus our evaluation on the latency-critical requests, we analyze the Post-Compose request and the Compose-Review request, which are the longest in SocialNetwork and MediaService, respectively.
Fig.~\ref{fig: bursty1000_0513_post_cdf} and Fig.~\ref{fig: diurnal1000_0513_post_cdf} depict the CDF of the Post-Compose request under heavy bursty and heavy diurnal workloads in SocialNetwork, while Figs.~\ref{fig: media_steady1000_0513_post_cdf}-\ref{fig: media_diurnal1000_0513_post_cdf} present the CDF of the Compose-Review request in MediaService under heavy steady, heavy bursty, and heavy diurnal workloads. The dashed lines indicate the P90 tail latency for each algorithm. Across all scenarios, Janus exhibits the lowest latency distribution, highlighting its strong congestion mitigation capability relative to baseline approaches.
\FloatBarrier
\section{Congestion Mitigation}
\begin{figure}[h]
    \centering
    \includegraphics[width=0.9\linewidth]{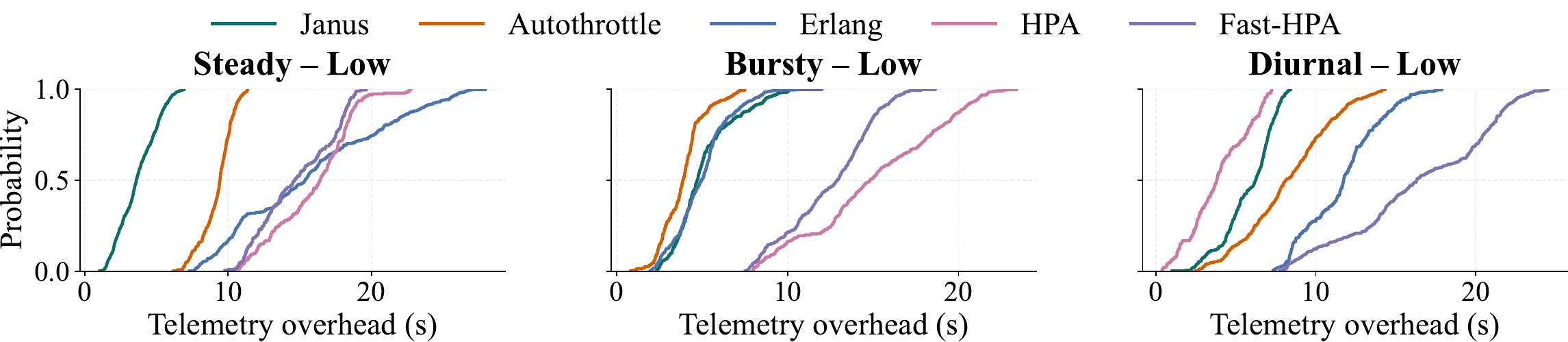}
    \caption{CDF of the telemetry overhead in SocialNetwork under light workload patterns.
    }
    \label{fig: social_telemetry_cdf_low_workloads}
\end{figure}

\begin{figure}[h]
    \centering
    \includegraphics[width=0.9\linewidth]{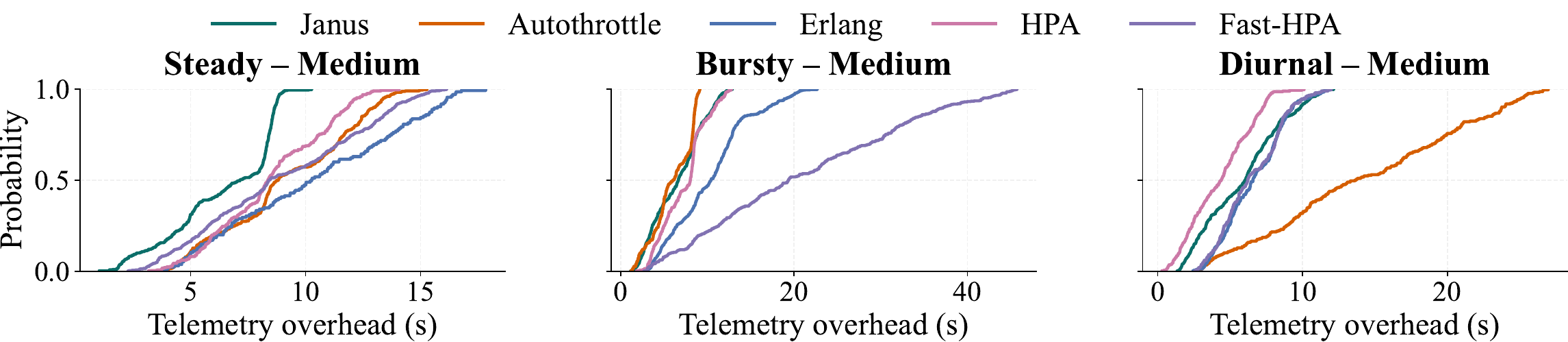}
    \caption{CDF of the telemetry overhead in SocialNetwork under medium workload patterns.
    }
    \label{fig: social_telemetry_cdf_medium_workloads}
\end{figure}

\begin{figure}[h]
    \centering
    \includegraphics[width=0.9\linewidth]{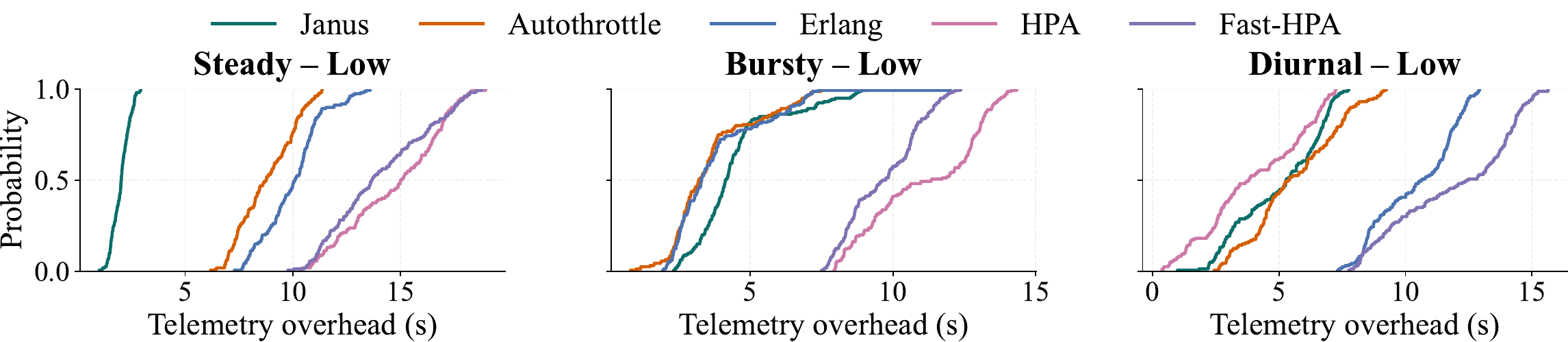}
    \caption{CDF of the telemetry overhead in MediaService under light workload patterns.
    }
    \label{fig: media_telemetry_cdf_low_workloads}
\end{figure}

\begin{figure}[h]
    \centering
    \includegraphics[width=0.9\linewidth]{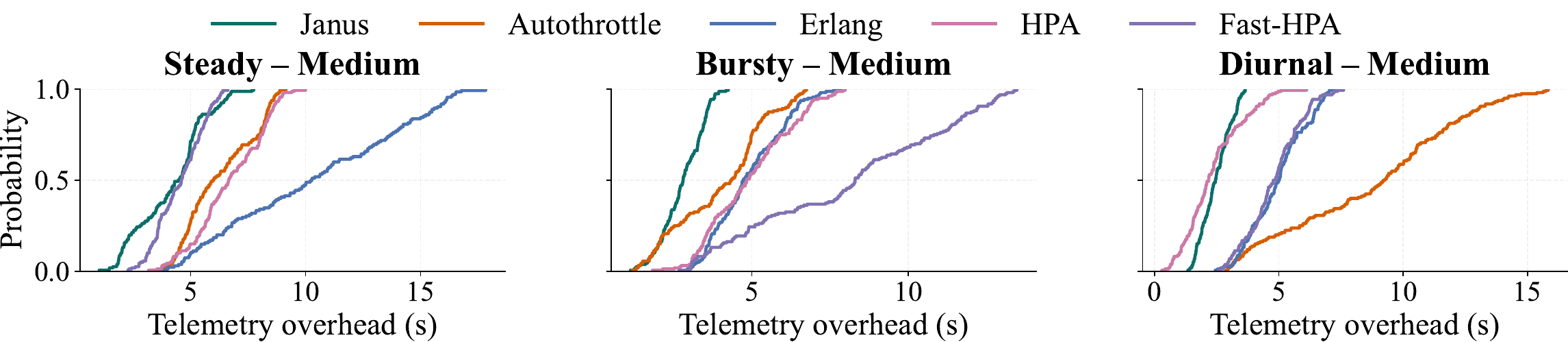}
    \caption{CDF of the telemetry overhead in MediaService under medium workload patterns.
    }
    \label{fig: media_telemetry_cdf_medium_workloads}
\end{figure}

\begin{figure}[h]
    \centering
    \includegraphics[width=0.9\linewidth]{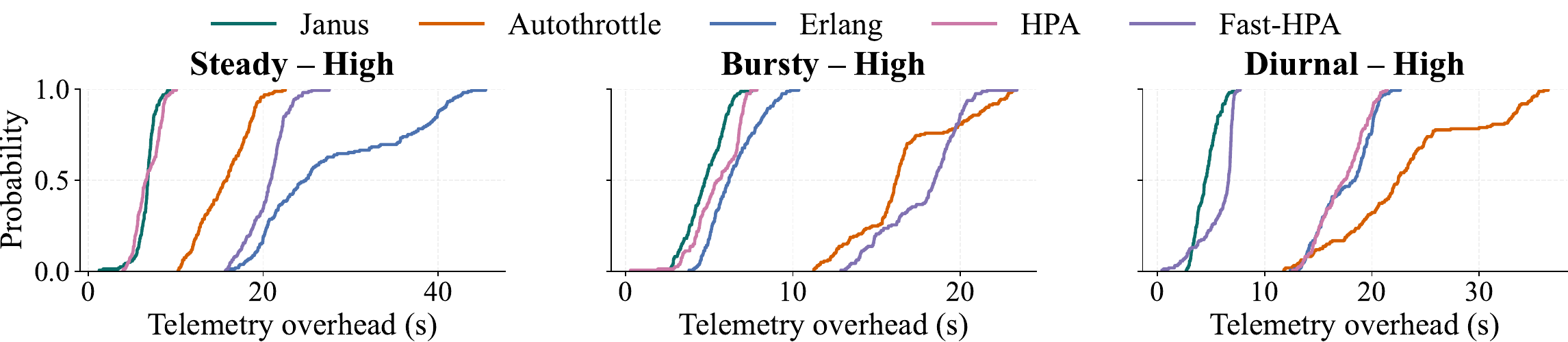}
    \caption{CDF of the telemetry overhead in MediaService under high workload patterns.
    }
    \label{fig: media_telemetry_cdf_high_workloads}
\end{figure}

Figs.~\ref{fig: social_telemetry_cdf_low_workloads}-\ref{fig: social_telemetry_cdf_medium_workloads} and Figs.~\ref{fig: media_telemetry_cdf_low_workloads}-\ref{fig: media_telemetry_cdf_high_workloads} present the CDFs of the telemetry overhead for SocialNetwork and MediaService under various workload patterns. 
Across all scenarios, Janus consistently concentrates telemetry overhead in a low-latency region, demonstrating effective congestion mitigation and stable trace collection. 
HPA exhibits comparable moderate telemetry overhead in most cases as its reactive scaling policies maintain relatively stable container counts during transient load spikes. Fast-HPA and Erlang, which adjust pods more frequently and admit requests without control,
incur higher telemetry overhead than HPA in most medium and heavy workload patterns.
In contrast, Autothrottle,
which relies on a vertical scaling strategy without increasing replica counts, experiences substantially higher telemetry overhead; this degradation is particularly pronounced under non-steady and heavier workloads.
\section{Experiment parameters}

The initial value for the queue-specific latency trend incorporation factor $\{\alpha_n^f\}_{n \in \mathcal{N}, f \in \mathcal{F}}$, and learning rate of the Adam optimizer are contingent upon the workload dynamics. 
Empirically, stable workloads permit a more aggressive initialization with larger values, whereas volatile workloads necessitate conservative settings to ensure convergence.
In our settings, for stable workload scenarios, we initialize $\{\alpha_n^f\}_{n \in \mathcal{N}, f \in \mathcal{F}}$ to $0.1$ and the learning rate to $1 \times 10^{-3}$. Conversely, for highly dynamic workloads, these parameters are set to $0.01$ and $1 \times 10^{-5}$, respectively. 
Analogously, the latency threshold for triggering admission control follows a similar rule across different requests. 
The corresponding initial bandwidth allocation after the admission trigger is determined based on the pre-learned bandwidth-queueing latency relationship. Other parameters are listed in Table~\ref{tab:rl_params}. The weight coefficients for virtual queue calculation are $(0.5, 0.3, 0.2)$. We evaluated other values, and this set achieved the best results.
\begin{table}[h]
    \centering
    \captionsetup{justification=centering}
    \caption{Experiment Parameters}
    \setlength{\tabcolsep}{12pt}
    \begin{tabular}{lc} 
        \toprule
        \textbf{Parameter} & \textbf{Value} \\
        \midrule
        Penalty factor $\lambda$ & 1 \\
        Bandwidth adjustment factor $\lambda'$ & 0.1 \\
        Latency-to-queue conversion factor $\epsilon$ & \(1 \times 10^{-3}\) \\
        Maximum bandwidth of request API & 6000 kbps \\
        Time window $d$ & 10 \\
        Maximum iteration count of Adam $m$ & 100 \\
        Loss convergence threshold $\xi$ & 0.01 \\
        Weight coefficients $(w_1, w_2,w_3)$ (best tuned) & (0.5, 0.3, 0.2) \\
        \bottomrule
    \end{tabular}
    \label{tab:rl_params}
\end{table}




\section*{Declaration of generative AI and AI-assisted technologies in the writing process}
During the preparation of this work, we used ChatGPT for language improvement and LaTeX formatting. After using this tool, we reviewed and edited the content as needed and take full responsibility for the content of this paper.